%% file: sigconf.tex
\documentclass[sigconf,pbalance]{acmart}

\usepackage{amsmath,booktabs,graphicx,mathtools,multirow,placeins}
\usepackage{xcolor,colortbl}
\makeatletter
\@ifundefined{KV@Gin@artifact}{\define@key{Gin}{artifact}[true]{}}{}
\makeatother
\copyrightyear{2027}
\acmYear{2027}
\setcopyright{cc}
\setcctype{by-nc-nd}
\acmConference[WSDM '27]{Proceedings of the Twentieth ACM International Conference on Web Search and Data Mining}{February 15--19, 2027}{Hong Kong, Hong Kong}
\acmBooktitle{Proceedings of the Twentieth ACM International Conference on Web Search and Data Mining (WSDM '27), February 15--19, 2027, Hong Kong, Hong Kong}
\acmDOI{10.1145/3862322.3863677}
\acmISBN{979-8-4007-3117-4/2027/02}
\newcommand{\method}{\textsc{Recap}}
\newcommand{\mask}{\textsc{Mask}}
\newcommand{\noerr}{\textsc{No-Error}}
\newcommand{\cata}{\mathcal{I}}
\newcommand{\legal}{\mathcal{A}}
\definecolor{TableOurs}{HTML}{EAF0F3}
\definecolor{TableGroup}{HTML}{F1F2F2}
\definecolor{GainTeal}{HTML}{3F6178}
\definecolor{MutedRed}{HTML}{8B1E2D}
\input{data/manuscript_results_macros.tex}

\input{data/generated_table2_full_rows.tex}
\input{data/generated_table3_panels.tex}
\input{data/generated_table4_rows.tex}
\input{data/generated_table5_rows.tex}

\begin{document}

\title{Beyond Late Fusion: Reciprocal Critique and Revocable Decoding for Multimodal Generative Recommendation}
\author{Ji Dai}
\orcid{0009-0006-6849-2138}
\affiliation{\institution{Beijing University of Posts and Telecommunications}\city{Beijing}\country{China}}
\email{daiji@bupt.edu.cn}
\author{Zhuang Zhuang}
\orcid{0000-0002-1227-117X}
\affiliation{\institution{Kuaishou Technology}\city{Beijing}\country{China}}
\email{zhuangzhuang@kuaishou.com}
\author{Rongfeng Guo}
\orcid{0009-0003-3744-3390}
\affiliation{\institution{Kuaishou Technology}\city{Beijing}\country{China}}
\email{rongfengguo.cs@gmail.com}
\author{Jie Chen}
\orcid{0009-0005-5345-8036}
\affiliation{\institution{Kuaishou Technology}\city{Beijing}\country{China}}
\email{chenjie20@kuaishou.com}
\author{Quan Fang}
\orcid{0000-0003-4190-1529}
\authornote{Corresponding authors: Quan Fang and Fei Pan.}
\affiliation{\institution{Beijing University of Posts and Telecommunications}\city{Beijing}\country{China}}
\email{qfang@bupt.edu.cn}
\author{Fei Pan}
\orcid{0009-0007-1739-0868}
\authornotemark[2]
\affiliation{\institution{Kuaishou Technology}\city{Beijing}\country{China}}
\email{panfei05@kuaishou.com}
\renewcommand{\shortauthors}{Ji Dai et al.}

\begin{abstract}
Several multimodal generative recommenders are trained with cross-conditioned objectives for textual and visual semantic identifier (SID) prediction, yet standard inference generates modality-specific candidates and fuses completed lists without critiquing individual decisions. On SynGR, nearly half of native Top-10 misses lie outside the union of four width-20 direct and reciprocal beams, beyond fixed-set reranking. We introduce \textbf{\method{}} (Reciprocal Evidence Critique with Actionable Prefix Repair), a 6.1M-parameter supervised correction plug-in for frozen backbones with compatible reciprocal interfaces. It localizes the first likely divergence, abstains without a credible legal alternative, and otherwise revokes and repairs the dependent suffix under refreshed evidence. Repaired proposals are rescored by the native model and compete for inclusion in the original fixed-width beam before unchanged fusion. Across MQL4GRec, MACRec, and SynGR on three Amazon categories, reciprocal critique improves localization over self critique in all nine settings. \method{} yields \PlanningNDCGMinGain--\PlanningNDCGMaxGain{} relative NDCG@10 gains while retaining over 98.9\% of native Top-10 hits. On SynGR, measured-cost comparisons favor it over wider native search within its latency budget, process-guided search, and a more expensive train-matched reranker.
\end{abstract}


\maketitle

\section{Introduction}
\begin{figure}[!t]
  \centering
  \includegraphics[width=\columnwidth]{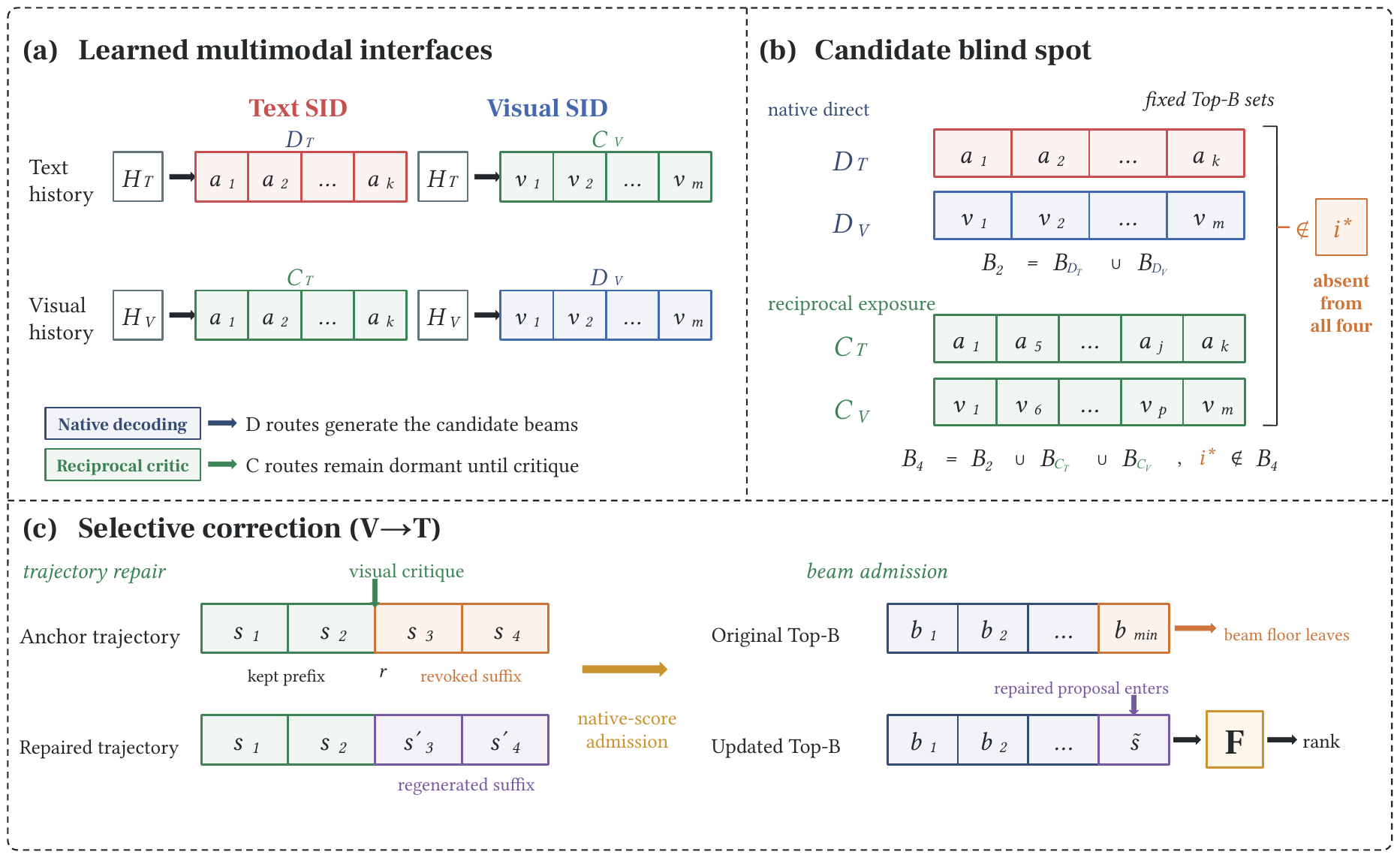}
  \caption{Capability gap: (a) direct and reciprocal SID interfaces; (b) targets outside the four-beam union; (c) reciprocal-guided suffix repair with native scoring and unchanged fusion.}
  \Description{A three-panel schematic explains the capability gap and selective correction. Panel (a) shows textual and visual histories feeding learned direct and reciprocal interfaces in the textual and visual SID spaces; direct routes generate native candidate beams, whereas reciprocal routes remain dormant until critique. Panel (b) separates native direct beams from explicitly queried reciprocal exposure and shows a target item absent from the union of all four fixed Top-B sets. Panel (c) shows a visual-to-text audit of an anchor trajectory: the trusted prefix is kept, the disputed suffix is revoked and regenerated, and the repaired proposal enters the fixed-width beam under native-score admission before the unchanged fusion and ranking stage.}
  \label{fig:teaser}
\end{figure}

Generative recommendation (GR) formulates retrieval as conditional sequence generation. Instead of scoring every item independently, the model emits a short semantic identifier (SID) that resolves to a catalog item~\cite{rajput2023tiger}. Hierarchical SIDs are particularly attractive: coarse codes select a semantic region and later codes progressively identify a leaf. This structure combines compact output vocabularies with constrained full-catalog decoding, and has become a central interface for modern generative recommenders.

Multimodal GR extends this idea by representing each item in textual and visual SID spaces. Text captures attributes, function, and language-level semantics; images expose appearance, shape, and visual style. Several recent models consequently learn much more than two independent next-item tasks. MQL4GRec trains cross-modal generation and alignment~\cite{zhai2025mql4grec}; MACRec adds reciprocal item- and sequence-level objectives around cross-modal quantization~\cite{zhang2026macrec}; and SynGR explicitly regularizes cross-modal synergy~\cite{chen2026syngr}. These objectives provide cross-conditioned predictive signals whose utility for decision-level inference remains underexplored.

In these models, however, inference remains markedly less interactive. A textual history directly generates textual candidates, a visual history directly generates visual candidates, and completed lists are combined by late fusion. Reciprocal prediction routes mainly serve as training supervision. Their standard decoding pipelines do not use these signals to critique prefix decisions along a realized direct trajectory. Fusion can reorder candidates already generated, but it cannot recover an item outside every supplied candidate list. This mismatch motivates our central question: \emph{can reciprocal predictive evidence act as a conservative inference-time critic that decides whether, where, and how a hierarchical SID trajectory should be revised?}

\begin{figure}[t]
  \centering
  \includegraphics[width=\columnwidth]{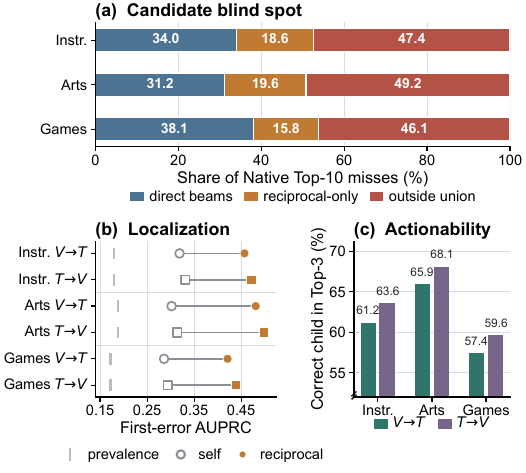}
  \caption{SynGR diagnostics: (a) native-miss provenance; (b) first-error AUPRC by direction; (c) correct-child Top-3 coverage (axis starts at 52\%). All beams have width 20.}
  \Description{A compact two-row figure uses a wide stacked bar above two small diagnostic panels to show the static candidate blind spot, reciprocal critic reliability, and correct-child Top-3 coverage.}
  \label{fig:motivation}
\end{figure}

This problem differs from ordinary uncertainty estimation---direct confidence can remain high after an early wrong branch, and later codes are evaluated under the corrupted prefix---and from four-way ensembling, since any static union still inherits finite-beam pruning. The opportunity lies in using the other view as \emph{structured counter-evidence} in the same output SID space, locating the earliest disputed level, and regenerating the suffix under a new legal prefix.

Figure~\ref{fig:teaser} contrasts fixed-set exposure with revision. Querying reciprocal routes expands the direct-beam union from $\mathcal B_2$ to $\mathcal B_4$; \method{} can change candidate membership by repairing a trajectory before native scoring and fusion. This turns reciprocal predictive signals into actionable feedback for revising hierarchical decoding decisions.

\method{} adds a supervised correction stage to frozen generative backbones, preserving their learned SID spaces and native ranking pipelines while enabling candidate revision.

Our contributions are threefold:
\begin{itemize}
  \item We identify a \emph{cross-modal train--inference utilization gap}: SynGR diagnostics reveal a substantial fixed-beam candidate blind spot, while reciprocal critique improves first-error localization across three multimodal generative backbones.
  \item We introduce \method{}, a lightweight supervised correction plug-in that combines reciprocal critique, actionable suffix revocation, and refreshed legal repair while preserving native candidate scoring and fusion.
  \item We demonstrate consistent ranking improvements across three frozen backbones and three Amazon categories, with strong preservation of native Top-10 hits; measured-cost comparisons and mechanism analyses on SynGR further establish the value of selective correction.
\end{itemize}

\section{Related Work}
\subsection{Sequential and Generative Recommendation}
Sequential recommenders learn from ordered histories~\cite{kang2018sasrec,sun2019bert4rec}; generative recommendation instead retrieves by emitting textual or learned identifiers~\cite{geng2022p5,tay2022dsi,wang2022nci}. Tree retrieval and hierarchical SIDs organize this decision coarse-to-fine~\cite{zhu2018tdm,zhu2019jtm,rajput2023tiger}, while recent work improves identifier construction, collaborative alignment, tokenization, and multimodal fusion~\cite{li2023minder,sun2023genret,hua2023itemids,zheng2023lcrec,wang2024letter,qu2024tokenrec,yang2024liger,wang2024eager}. \method{} assumes such a trained SID space and addresses a different failure: an early wrong branch confines every later decision to the wrong subtree of the identifier hierarchy.

\subsection{Multimodal Generative Recommendation}
\begingroup\sloppy
Multimodal recommenders incorporate visual and textual content through representation learning, graph propagation, or self-supervised alignment~\cite{deldjoo2022multimedia,wei2019mmgcn,zhou2023freedom,wei2023mmssl,li2024alignrec}. Multimodal GR brings these signals into the generative interface: VIP5 conditions language-based recommendation on images~\cite{geng2023vip5}; MQL4GRec learns cross-modal generation tasks~\cite{zhai2025mql4grec}; MACRec adds reciprocal item- and sequence-level generation~\cite{zhang2026macrec}; and SynGR targets synergy through saliency-aware masking and regularization~\cite{chen2026syngr}. The standard inference pipelines considered here generate modality-specific candidates and fuse completed lists, without using cross-conditioned signals for trajectory-level critique. \method{} instead evaluates direct and reciprocal beliefs over the same legal children of a realized SID trajectory, revises candidate membership, and reuses the native fusion rule unchanged.
\par\endgroup

\subsection{Corrective Decoding and Selective Repair for Semantic IDs}
Hierarchical SID generation introduces a structural dependency: once an early token selects the wrong branch, later tokens are generated under a corrupted prefix. Recent GR work therefore intervenes in decoding itself. PROMISE scores intermediate prefixes with a process reward model; GRC learns generation--reflection--correction trajectories; masked-diffusion GR relaxes a fixed autoregressive order; and HCGRec uses target-prefix hints during reinforcement-learning post-training~\cite{guo2026promise,xing2026grc,shah2025maskgr,mu2026mdgr,zhang2026hcgrec}. More generally, beam search is not a neutral approximation: beam-aware training, stopping, rescoring, and search-error analyses show that finite beams may prune useful prefixes or prefer flawed completed sequences~\cite{wiseman2016beam,huang2017optimalbeam,yang2018beamcurse,stahlberg2019searcherrors,meister2020beamquestion}. Constrained decoding instead preserves validity or specified conditions through grid allocation, dynamic beams, multimodal constraints, or logical lookahead~\cite{hokamp2017gridbeam,post2018dynamicbeam,anderson2017constrainedcaptioning,lu2021neurologic,lu2022neurologica}.

Completed sequences also need not remain immutable. Deliberation, iterative refinement, insertion, and learned editing revise an initial trajectory~\cite{xia2017deliberation,lee2018iterative,stern2019insertion,malmi2019lasertagger,mallinson2020felix}; diffusion language models replace one-pass commitment with repeated denoising~\cite{austin2021d3pm,li2022diffusionlm,he2023diffusionbert,lou2024sedd,sahoo2024mdlm}; and learned critics or process verifiers provide feedback for selection and revision~\cite{lezama2022tokencritic,lightman2024verify,gou2024critic}. Because confidence does not establish correctness, reject-option and selective-classification work evaluates whether to act through calibration, trust, and risk--coverage trade-offs~\cite{bartlett2008reject,guo2017calibration,geifman2017selective,geifman2019selectivenet,jiang2018trust,liuziyin2019deepgamblers,cattelan2024confidence}.

PROMISE guides prefix search with process-level verification, whereas GRC learns generation--reflection--correction trajectories. \method{} differs in its feedback source and target: the complementary modality critiques legal decisions along a realized direct SID trajectory in the same output space. The backbone, final beam width, and fusion remain unchanged. It reopens a legal subtree only when the first divergence is actionable; otherwise it abstains.

\begin{figure*}[!t]
  \centering
  \includegraphics[width=\textwidth]{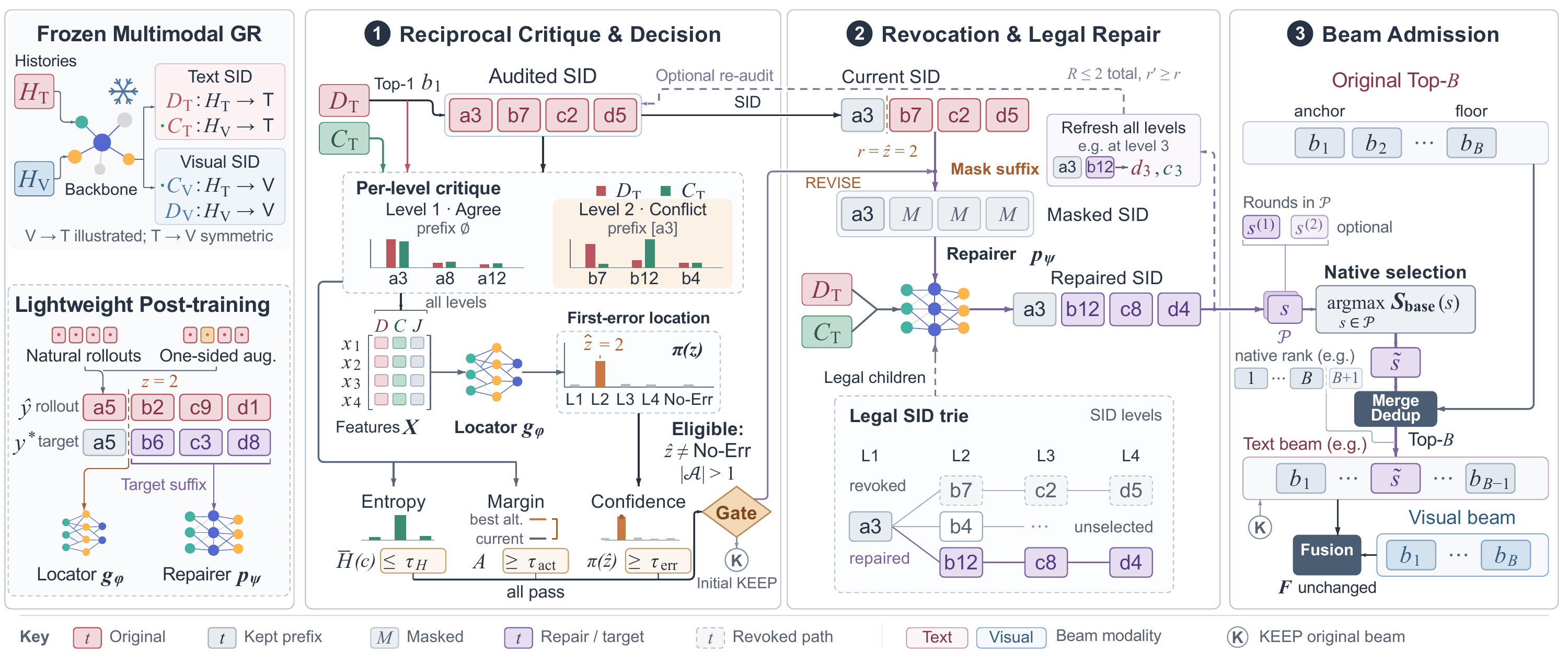}
  \caption{\method{} overview. Offline supervision trains the locator and repairer; all parameters are fixed online. All-level features (D/C/J: direct, reciprocal, joint) support gated legal suffix repair. Refinement stops on failed authorization, no change, or budget exhaustion, retaining existing proposals. Native selection, merge/deduplication, and Top-$B$ admission preserve beam width and fusion $F$. Initial KEEP retains the original beam. Bars, ranks, and admission are illustrative; network icons are schematic.}
  \Description{Four columns show frozen multimodal generation and offline post-training, reciprocal critique and decision, legal suffix repair, and beam admission. Text and visual tray colors identify modality independently of token-state fills. Natural rollouts and one-sided augmentation provide parallel supervision sources: first divergence z supervises the locator and the target suffix supervises the repairer. Online, direct and reciprocal evidence audit every level of the top direct candidate. The displayed Level 1 and Level 2 have empty and a3 prefixes respectively; they are distinct levels, not a two-way choice. All-level features feed the locator, whose distribution covers all levels and No-Error. Eligible cases have a predicted error and more than one legal child; entropy, alternative margin, and locator confidence must all pass their thresholds. Initial KEEP preserves the original beam via paired K ports. REVISE authorizes masking at the predicted first-error position. The repairer receives the masked SID, direct and reciprocal evidence, and legal children from the trie. The example retains a3 and replaces b7-c2-d5 with b12-c8-d4; the trie also shows unselected b4 and omitted descendants. Repaired output enters the proposal pool and optionally refreshes all levels for re-audit. Refinement stops upon failed authorization, no change, or budget exhaustion, retaining existing legal proposals. Native selection picks the highest-direct-score proposal across rounds. The original scored beam bypasses selection and joins the proposal at Merge/Dedup; Top-B admission preserves beam width. The rank example illustrates the cutoff, not unconditional admission. The final text and parallel visual beams enter unchanged fusion F.}
  \label{fig:method}
\end{figure*}

\section{Problem Setup}
\subsection{Multimodal Recommendation in Two SID Spaces}
Let \(\cata\) be an item catalog and \(i^*\in\cata\) a user's next item. Each item has independently constructed textual and visual SIDs,
\begin{equation}
\mathbf y_i^T=(y_{i,1}^T,\ldots,y_{i,L_T}^T),\qquad
\mathbf y_i^V=(y_{i,1}^V,\ldots,y_{i,L_V}^V).
\end{equation}
The two spaces may differ in depth, branching factor, and code semantics. We assume no position-wise alignment; their only necessary correspondence is item identity. Native disambiguation tokens are included in \(\mathbf y_i^m\), so the SID-to-item mapping used for supervision is unique under each backbone's collision policy. For modality-specific histories \(H_T,H_V\), the direct and reciprocal routes are
\begin{align}
D_T&=p_\theta(\mathbf y^T\mid H_T), & D_V&=p_\theta(\mathbf y^V\mid H_V),\nonumber\\
C_T&=q_{V\rightarrow T}(\mathbf y^T\mid H_V), & C_V&=q_{T\rightarrow V}(\mathbf y^V\mid H_T).
\end{align}
The subscript denotes the output SID space. Thus \(D_T\) and \(C_T\) are comparable distributions over textual codes despite conditioning on different modality histories; likewise for \(D_V,C_V\). For each audited space, \method{} requires a callable reciprocal distribution over the same legal next-token set as the direct route. Models lacking this interface require an additional predictor or adaptation procedure, outside our evaluation.

Native inference beam-decodes \(D_T,D_V\), maps their SIDs to item candidates, and applies a fixed fusion rule \(F\). We retain \(F\), the final direct beam width, and the native ranking score; critique and repair add inference computation. Given a direct candidate, our task is instead to decide whether its hierarchical path is credible, locate the first likely error, and repair it only when reciprocal evidence identifies an actionable legal alternative.

\subsection{Legal-Set Normalization}
For modality \(m\in\{T,V\}\), let \(\legal_m(\mathbf y_{<\ell})\) be legal children after prefix \(\mathbf y_{<\ell}\). Comparing raw logits is misleading when illegal codes or output masks differ. We normalize both heads within the same legal set:
\begin{align}
d_{m,\ell}(u)&=\frac{\exp a^D_{m,\ell}(u)}{\sum_{v\in\legal_m(\mathbf y_{<\ell})}\exp a^D_{m,\ell}(v)},\\
c_{m,\ell}(u)&=\frac{\exp a^C_{m,\ell}(u)}{\sum_{v\in\legal_m(\mathbf y_{<\ell})}\exp a^C_{m,\ell}(v)}.
\end{align}
Both are evaluated under the direct candidate's current prefix. The reciprocal route therefore critiques a decision in the same output space; \method{} never compares a text token with a visual token.

\subsection{Static Candidate Sets and Revision Opportunity}
Let \(\mathcal B_{D_T}\) and \(\mathcal B_{D_V}\) denote item sets produced by the two direct beams, and let \(\mathcal B_{C_T},\mathcal B_{C_V}\) denote sets exposed by explicitly querying reciprocal routes with the same width. We define
\begin{equation}
\mathcal B_2=\mathcal B_{D_T}\cup\mathcal B_{D_V},\qquad
\mathcal B_4=\mathcal B_2\cup\mathcal B_{C_T}\cup\mathcal B_{C_V}.
\end{equation}
For a target missed by native fused Top-10, membership in \(\mathcal B_2\) identifies a ranking/fusion residual; membership in \(\mathcal B_4\setminus\mathcal B_2\) identifies an exposure opportunity available from dormant reciprocal routes. No reranker restricted to \(\mathcal B_4\) can recover the difficult cohort \(\mathcal M_{\mathrm{blind}}=\{u:i_u^*\notin\mathcal B_4(u)\}\); revision must change the candidate set itself.

Within a fixed output SID space, suppose candidate \(\hat{\mathbf y}\) first diverges from the target at level \(r\). Reopening from \(r\) defines the legal region
\begin{equation}
\mathcal R(\hat{\mathbf y},r)=\{i\in\cata:\mathbf y_{i,<r}=\hat{\mathbf y}_{<r}\}.
\end{equation}
It is possible that \(i^*\in\mathcal R(\hat{\mathbf y},r)\setminus\mathcal B_4\): the trusted prefix is correct, but all finite beams chose the wrong child or pruned the correct continuation. This establishes the capability difference between revision and reranking. It does not imply that every item in \(\mathcal M_{\mathrm{blind}}\) is repairable; localization, direction selection, and finite-budget search each introduce an observable loss that we measure separately.

\section{Method}
\subsection{Overview}
After native beam generation, \method{} critiques the top direct trajectory using same-output-space reciprocal evidence. A locator estimates the first target-relative divergence, and a separate gate decides whether to repair its dependent suffix. Legal proposals are rescored by the frozen backbone and merged before unchanged fusion. Figure~\ref{fig:method} separates supervised post-training from this selective inference procedure.

\subsection{Reciprocal Critique and Actionability}
The base decoder first generates \(B\) candidates \(\{\hat{\mathbf y}_{m}^{(b)}\}_{b=1}^B\) in each SID space. \method{} designates the highest-scoring trajectory in each modality as the \emph{revision anchor} and audits all its levels; the other \(B-1\) hypotheses remain untouched. This limits audit cost and intervention scope; it does not assume that the top trajectory is the optimal repair seed. The evidence vector contains direct and reciprocal support for the committed token, top-two margins, normalized entropies, Jensen--Shannon disagreement, and shared-alternative agreement. A lightweight locator then maps the feature sequence to
\begin{align}
\mathbf x_{m,\ell}&=f(d_{m,\ell},c_{m,\ell},\hat y_{m,\ell},\mathbf y_{m,<\ell}),\nonumber\\
\boldsymbol\pi_m&=g_\phi(\mathbf x_{m,1:L_m})\in\Delta^{L_m+1},
\end{align}
over \(\{1,\ldots,L_m,\noerr\}\). For a frozen rollout \(\hat{\mathbf y}\) and target \(\mathbf y^*\), supervision is
\begin{equation}
z(\hat{\mathbf y},\mathbf y^*)=
\begin{cases}
\min\{\ell:\hat y_\ell\neq y^*_\ell\},&\hat{\mathbf y}\neq\mathbf y^*,\\
\noerr,&\text{otherwise}.
\end{cases}
\end{equation}
Here ``first error'' means the earliest SID divergence from the observed next-item target. It is single-positive, target-relative supervision, not evidence that alternative items or branches are semantically irrelevant. Beliefs under a diverged prefix do not evaluate the target continuation. Before feature construction, we fit one temperature per route on validation NLL. The locator also receives rank and within-level quantile features, which are invariant to logit scale. Its two layers add learned depth and route-type embeddings to \(\mathbf x_{m,\ell}\), mask padded levels, and score every level together with a learned \noerr{} query; parameters are shared across audit directions within a backbone. Here \noerr{} denotes a target-matching trajectory for locator supervision; KEEP/ABSTAIN is the subsequent inference decision, which can also preserve a predicted divergent but non-actionable anchor. We train on natural top-trajectory errors from the training split so that the locator observes the structured suffixes encountered at deployment. One-sided hierarchical corruption augments rare depths while keeping the opposite modality intact: after replacing a legal child at sampled depth, we draw all descendants from its new subtree. Natural and corrupted examples are mixed 3:1, with a natural-only ablation.

Detectability does not imply repairability. A reciprocal route may disagree yet remain diffuse, or both routes may be wrong. For proposed level \(\ell\), we form a tempered product score and its best-alternative margin:
\begin{align}
s_{m,\ell}(u)&=\lambda\log d_{m,\ell}(u)+(1-\lambda)\log c_{m,\ell}(u),\nonumber\\
A_{m,\ell}&=\max_{u\in\legal_m(\hat{\mathbf y}_{<\ell})\setminus\{\hat y_\ell\}}s_{m,\ell}(u)-s_{m,\ell}(\hat y_\ell).
\end{align}
Let \(\hat z=\arg\max_z\pi_m(z)\). The plug-in abstains for \(\hat z=\noerr\) or a singleton legal set; the alternative margin and normalized entropy are defined only when legal alternatives exist. For other cases it abstains if \(\pi_m(\hat z)<\tau_{\mathrm{err}}\), \(A_{m,\hat z}<\tau_{\mathrm{act}}\), or normalized reciprocal entropy \(\bar H(c)=H(c)/\log|\legal_m(\hat{\mathbf y}_{<\hat z})|\) exceeds \(\tau_H\). Here \(\lambda\) weights direct evidence and \(1-\lambda\) weights reciprocal evidence. Thresholds and \(\lambda\) are selected on validation and then frozen. 
 Table~\ref{tab:mechanism} separately reports the Always-revise stress test. The two components have distinct roles: \(g_\phi\) estimates where the path first failed, whereas \(A\) tests whether available evidence supplies a credible direction. The gate treats KEEP/ABSTAIN as a first-class decision: consensus enters only as soft evidence aggregation, and shared-alternative agreement serves only as a locator feature.

\subsection{Revocation, Repair, and Reintegration}
If the gate accepts \(\hat z=r\), \method{} preserves \(\hat{\mathbf y}_{<r}\) and revokes \(\hat{\mathbf y}_{r:L_m}\):
\begin{equation}
(\hat{\mathbf y}_{<r},\hat{\mathbf y}_{r:L_m})
\longrightarrow
(\hat{\mathbf y}_{<r},[\mask]_{r:L_m}).
\end{equation}
The prefix preceding the predicted divergence is retained, while its dependent suffix is regenerated within the corresponding legal subtree. The entire suffix is removed because a residual code is meaningful only under its ancestors. Replacing token \(r\) while retaining descendants from the old branch can produce an illegal or semantically incoherent path. Revocation is consequently a catalog operation: retain evidence judged reliable, reopen the disputed subtree, and search only within its legal descendants.

\method{} repairs the revoked suffix through legal, cross-modal evidence-conditioned generation and refreshes beliefs under the updated prefix for further gated refinement. Parameter-free PoE and learned one-shot controls isolate the contributions of learned repair and iterative refinement under the same gate and final beam width. A parameter-free product-of-experts (PoE) chooses each legal suffix token using
\begin{equation}
p_{\mathrm{PoE}}(u\mid\mathbf y_{<k})\propto d_{m,k}(u)^\lambda c_{m,k}(u)^{1-\lambda}.
\end{equation}
A learned one-shot repairer predicts the revoked suffix as
\begin{equation}
p_\psi(\mathbf y_{r:L}\mid\mathbf y_{<r},\mathbf d,\mathbf c,m)
=\prod_{k=r}^{L}p_\psi(y_k\mid\mathbf y_{<k},d_{m,k},c_{m,k},m).
\end{equation}
Each decoder input concatenates the preserved-prefix state, frozen direct and reciprocal route summaries, a depth embedding, and a modality embedding; a trie mask restricts every factor to \(\legal_m(\mathbf y_{<k})\). The two-layer decoder is shared across audit directions within a backbone and is trained on the same 3:1 mixture of natural and one-sided corrupted suffixes. Headline \method{} uses the full variant, with at most \(R=2\) refinement rounds. Round one completes the masked suffix left-to-right. We then recompute the complete feature sequence under the proposal and rerun \(g_\phi\). If it predicts a gated level \(r'\ge r\), the next round reopens from \(r'\) and regenerates that sub-suffix; otherwise refinement stops. It also stops when the proposal is unchanged or the budget is exhausted. The highest-direct-score legal proposal from these rounds is passed to reintegration; it need not outrank the audited anchor.

If repair continues after changing \(\hat y_2\), the old belief \(c_3(\cdot\mid\hat y_1,\hat y_2,H_{\bar m})\) no longer evaluates the updated prefix. Refreshing both beliefs keeps subsequent decisions prefix-consistent, but does not establish an accuracy benefit from extra rounds. Section~\ref{sec:search} compares this refinement with one-shot repair. Masked denoising is one implementation; no diffusion schedule is required.

For an accepted repair, the proposal receives only the backbone's original direct scoring function, \(S_m^{\mathrm{base}}(\mathbf y)\), including native length normalization. We merge it with the untouched \(B\)-candidate direct beam, deduplicate by item ID, and retain the top \(B\) direct scores. Thus a repair must beat the beam floor, not the already top-ranked anchor. Critic confidence, locator probability, and actionability never enter ranking; invalid or low-scoring proposals leave the beam unchanged. Textual and visual lists then enter the original \(F\). \method{} changes candidate membership while preserving both final slot count and ranking protocol.

\subsection{Training and End-to-End Inference}
The backbone remains frozen, but the locator and repairer require supervised post-training. We cache training-split direct rollouts and legal belief summaries, then minimize
\begin{equation}
\mathcal L_{\method}=\mathcal L_{\mathrm{loc}}+\eta\mathcal L_{\mathrm{rep}},\qquad
\mathcal L_{\mathrm{loc}}=-\log\pi_m(z),
\end{equation}
where \(\mathcal L_{\mathrm{rep}}\) is suffix cross-entropy from the true first error, with \(\eta=0\) for PoE. No test examples are used for threshold or variant selection.

Target-side labels supervise only the new locator and repairer. Identical-capacity self-only and shuffled-reciprocal controls distinguish route evidence from added capacity; PoE and one-shot controls probe repair complexity.

Let \(\mathcal F\) be one batched model evaluation. Auditing adds reciprocal evaluation along at most \(L\) anchor prefixes per modality, batched in practice; the locator itself costs \(O(Lh)\). If fraction \(\rho\) passes the gate, iterative repair adds at most \(O(\rho R\mathcal F)\). Final fusion and full-catalog lookup retain the backbone's complexity. This makes selectivity computationally as well as statistically important.

Online inference receives histories and candidate prefixes, never target-side images, future interactions, or oracle labels. Offline rollout construction and plug-in training incur adaptation costs separate from the online latency reported below.

\section{Experiments}
\subsection{Experimental Setup}
\label{sec:setup}
We evaluate four aspects of \method{}: reciprocal-critic actionability, effectiveness across frozen backbones and datasets, comparison with measured-cost alternatives, and the mechanisms governing selective revision.

\paragraph{Data and metrics.}
We use the Amazon 2018 data~\cite{ni2019justifying} under the shared 5-core, leave-one-out, full-catalog protocol~\cite{zhai2025mql4grec,zhang2026macrec,chen2026syngr}. Table~\ref{tab:data} reports the resulting scale. We measure Hit Rate (H) and NDCG (N) at 5 and 10 with each backbone's collision handling and constrained decoder.

\begin{table}[t]
\centering
\caption{Amazon 2018 datasets after shared 5-core filtering.}
\label{tab:data}
\small
\setlength{\tabcolsep}{5.4pt}
\renewcommand{\arraystretch}{1.04}
\begin{tabular}{lrrr}
\toprule
Dataset & Users & Items & Interactions\\
\midrule
Instruments & 17,112 & 6,250 & 136,226\\
Arts & 22,171 & 9,416 & 174,079\\
Games & 42,259 & 13,839 & 373,514\\
\bottomrule
\end{tabular}
\end{table}

\paragraph{Backbones and training.}
We instantiate \method{} on MQL4GRec, MACRec, and SynGR. MQL4GRec and MACRec expose bidirectional cross-conditioned tasks directly. For SynGR, we freeze its joint model, split the SID segments, and query its published view-conditioned segment objectives under teacher forcing on the \emph{realized candidate prefix}, never the benchmark target prefix. Direct and reciprocal queries are normalized over the same legal child set; target SIDs supervise training labels only and are unavailable to test-time queries. The wrapper supplies read-only, same-output-space beliefs: it changes neither the legal candidates nor the backbone's direct score or fusion, and its computation is included in measured end-to-end latency. A two-layer locator and repair decoder add 6.1M parameters. They are trained for eight epochs on cached training-split rollouts with AdamW (learning rate $2\times10^{-4}$, batch 512); validation selects gates, evidence mixing, stopping, and all comparison-model hyperparameters. The natural/corrupted training ratio is 3:1 unless stated otherwise. The SynGR sensitivity profile uses \(\lambda=0.40\), \(\tau_{\mathrm{err}}=0.65\), \(\tau_{\mathrm{act}}=0.40\), and \(\tau_H=0.70\), with \(B=K_{\mathrm{rep}}=20\) and at most \(R=2\) rounds.

\paragraph{Fair comparisons and statistics.}
Controlled comparisons use the same histories, SIDs, tries, and frozen checkpoints. \method{} retains native final beam widths and fusion; the search widths and route combinations of competing decoders are specified separately. Four-way ensembling calibrates route scores on validation. Separately, the 6.3M-parameter train-matched reranker is trained on the same training-split rollouts as \method{}, uses only scores and presence bits from the fixed four-beam union, and uses validation only for tuning and early stopping. Our PROMISE-style control trains a self/process prefix verifier on those same rollouts and guides legal trie search without reciprocal features; its width is selected under the same measured latency budget. Wider native beams use the frozen grid $\mathcal G=\{20,30,40,50,60\}$. For setting $d$, $B_d^*$ is the largest grid width whose measured latency does not exceed \method{}; it is selected from latency alone. Latency is measured end to end on one A100-80GB at batch 256 after 200 warm-up and 1,000 timed batches, excluding preprocessing and cached-trie construction uniformly. We run five paired seeds. Primary uncertainty uses a hierarchical bootstrap that resamples seeds and then paired users within each sampled seed; published values are contextual references and never enter paired comparisons.

\paragraph{Reproducibility.}
We hash checkpoints, SIDs, tries, splits, fusion, and plug-in artifacts; join cached routes by stable sample ID; and store legal-set distributions needed to recompute ranks, entropy, and actionability. Model selection uses validation only, while paired seed and user outcomes are retained for recomputation.

\subsection{Reciprocal Critique Diagnostics}
On SynGR, Figure~\ref{fig:motivation}(a) partitions native fused Top-10 misses: 31.2--38.1\% of targets are in direct beams, another 15.8--19.6\% are exposed only by reciprocal beams, and 46.1--49.2\% lie outside the four-way width-20 union. A fixed-union scorer cannot recover the last group. For first-error detection, each (user, audit direction, SID level) tuple is a binary instance: the oracle first-divergence level is positive and all other levels are negative; non-divergent trajectories contribute only negatives. Reciprocal AUPRC exceeds self-only AUPRC in both directions on all three datasets (0.421--0.498 versus 0.286--0.331; prevalence 0.172--0.188). Among true first-divergence cases, reciprocal Top-3 contains the oracle legal child in 57.4--68.1\% of cases. This measures repair opportunity, not final rescue.

\begin{figure}[!b]
  \centering
  \includegraphics[width=\columnwidth]{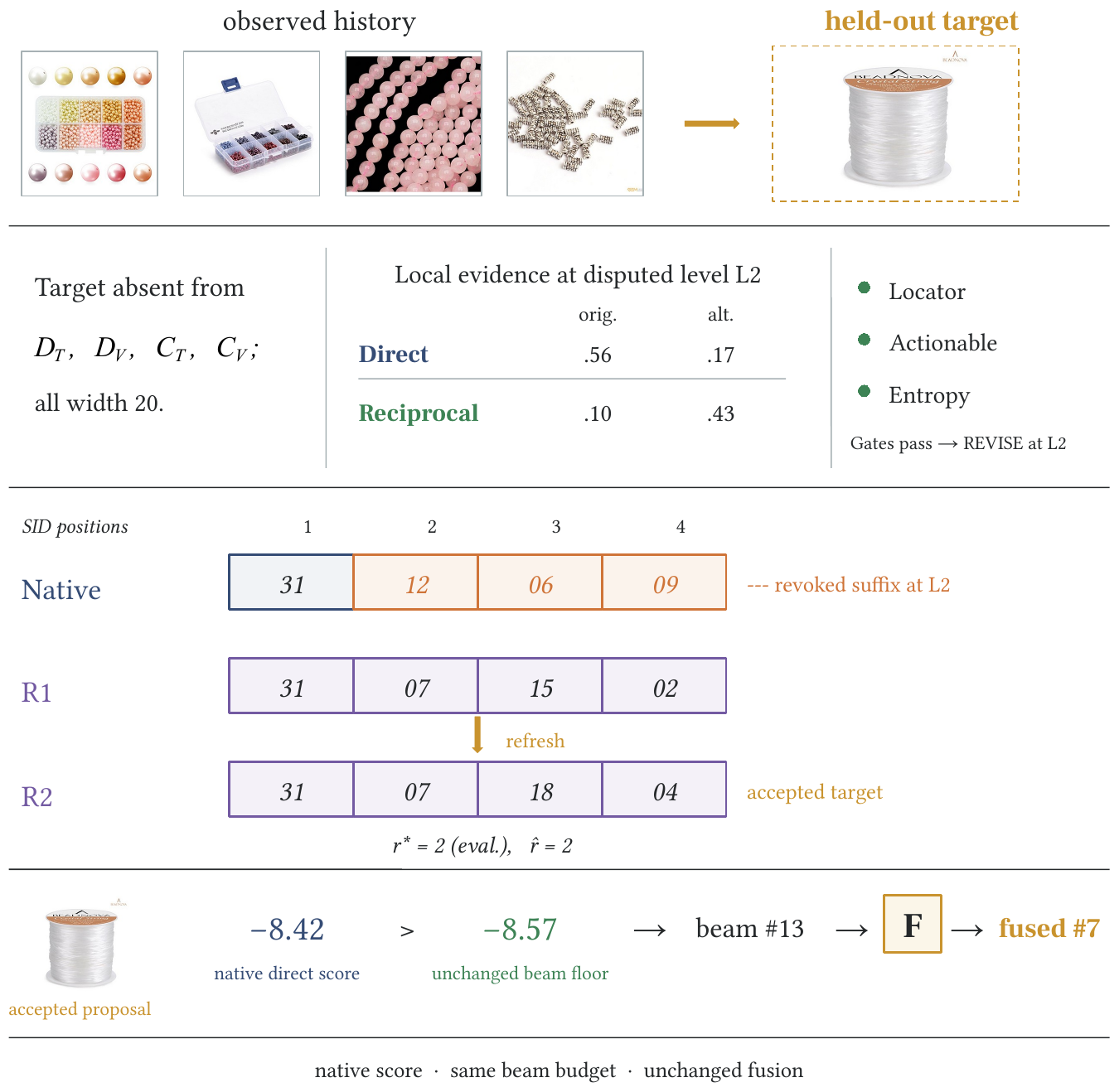}
  \caption{Illustrative Arts repair from outside all four width-20 beams to fused Top-10. The held-out target is shown only for offline interpretation, not supplied at inference. Partial, two-decimal probabilities do not suffice to verify the full gate inputs.}
  \Description{Observed Arts catalog images lead to a held-out target that is absent from the four direct and reciprocal route beams, each of width 20. At disputed level L2, direct evidence assigns 0.56 to the original child and 0.17 to the alternative, whereas reciprocal evidence assigns 0.10 and 0.43; the locator, actionability, and entropy gates pass. The native suffix is revoked, round R1 is refreshed into round R2, and the accepted proposal matches the evaluated repair level. Its native direct score of -8.42 exceeds the unchanged beam floor of -8.57, yielding direct rank 13 and fused rank 7 under the unchanged fusion rule.}
  \label{fig:case}
\end{figure}

Figure~\ref{fig:case} traces an Arts target outside all four beams. Opposing direct and reciprocal preferences support a gated revision at $L2$, matching the offline oracle. After two rounds, the repaired SID beats the native beam floor ($-8.42>-8.57$), enters at direct rank 13, and reaches fused rank 7.

\begin{table*}[t]
\centering
\caption{Full-catalog performance. Published values are transcribed verbatim from MACRec Table 2 as non-protocol-matched context; only paired Native/$+\method{}$ rows support claims.}
\label{tab:main}
\small
\setlength{\tabcolsep}{0.75pt}
\renewcommand{\arraystretch}{1.02}
\begin{tabular*}{\textwidth}{@{\extracolsep{\fill}}l*{12}{c}@{}}
\toprule
& \multicolumn{4}{c}{Instruments} & \multicolumn{4}{c}{Arts} & \multicolumn{4}{c}{Games}\\
\cmidrule(lr){2-5}\cmidrule(lr){6-9}\cmidrule(lr){10-13}
Method & H@5 & H@10 & N@5 & N@10 & H@5 & H@10 & N@5 & N@10 & H@5 & H@10 & N@5 & N@10\\
\midrule
\GeneratedUnifiedMainRows
\bottomrule
\end{tabular*}
\par\noindent\parbox{\textwidth}{\footnotesize\emph{Paired uncertainty:} seed-level SD of $\Delta$N@10 is at most 0.0019, and 44/45 seed deltas are positive.}
\end{table*}

\subsection{Overall Performance}
\method{} improves all four ranking metrics across the nine backbone--dataset settings in Table~\ref{tab:main}. Relative NDCG@10 gains over native decoding range from \PlanningNDCGMinGain{} to \PlanningNDCGMaxGain{} (\PlanningNDCGMeanGain{} on average), while absolute H@10 gains range from 0.0053 to 0.0080. These gains use paired Native/$+\method{}$ comparisons; the source-tagged published results provide contextual references.

\begin{figure}[t]
  \centering
  \includegraphics[width=\columnwidth]{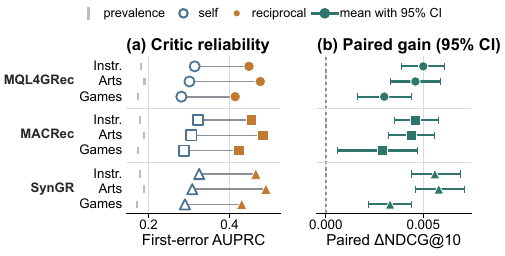}
  \caption{Across nine settings: (a) first-error AUPRC; (b) paired NDCG@10 gains over Native with 95\% bootstrap intervals.}
  \Description{Two side-by-side panels show nine self-versus-reciprocal critic comparisons and nine paired NDCG at 10 effects with confidence intervals.}
  \label{fig:generality}
\end{figure}

Figure~\ref{fig:generality} reports reciprocal AUPRC above its same-capacity self baseline in all nine settings. The 95\% hierarchical seed/user bootstrap intervals for paired NDCG@10 gains over Native also exclude zero in every setting.

\subsection{Measured-Cost Comparisons}
\label{sec:search}
\begin{figure}[t]
  \centering
  \includegraphics[width=0.94\columnwidth]{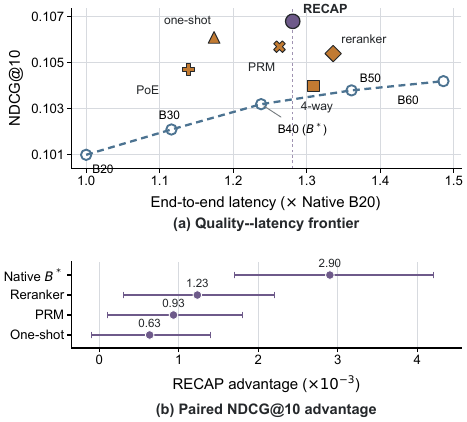}
  \caption{SynGR cost comparisons: (a) Arts quality--latency frontier; (b) gains over four controls, equally averaged across three datasets, with 95\% paired intervals.}
  \Description{Two vertically stacked panels show NDCG at 10 against normalized latency and paired RECAP advantages over measured-cost controls.}
\label{fig:cost-frontier}
\end{figure}

Figure~\ref{fig:cost-frontier}(a) and Table~\ref{tab:search} compare alternative uses of inference budget. On SynGR/Arts, widening native search from $B20$ to $B40$ within \method{}'s measured latency budget raises NDCG@10 from 0.1010 to 0.1032; the first over-budget point, $B50$, reaches 0.1038. Four-way ensembling and a train-matched reranker reach 0.1040 and 0.1054. Parameter-free PoE reaches 0.1047, PRM-guided prefix search 0.1057, and one-shot repair 0.1061, versus 0.1068 for refreshed \method{}. These comparisons evaluate alternative uses of inference computation; the controlled ablations in Table~\ref{tab:mechanism} further probe reciprocal evidence, localization, and selective repair.

\begin{table*}[t]
\centering
\caption{Measured-cost controls. H@10/N@10 are absolute metrics; end-to-end latency is normalized to Native $B=20$. Latency I/A/G lists Instruments/Arts/Games. \textsuperscript{$\star$} marks the latency-selected $B_d^*$.}
\label{tab:search}
\small
\setlength{\tabcolsep}{2.7pt}
\renewcommand{\arraystretch}{1.02}
\begin{tabular*}{\textwidth}{@{\extracolsep{\fill}}lccccccc@{}}
\toprule
\GeneratedTableThreeRows
\bottomrule
\end{tabular*}
\end{table*}

The latency-selected $B_d^*$ is $B40$ for Instruments and Arts and $B50$ for Games; the next grid width exceeds \method{} latency in each case. Figure~\ref{fig:cost-frontier}(b) shows positive paired intervals against $B_d^*$, the train-matched reranker, and PRM-guided search. Full \method{} has the highest point-estimate NDCG@10 on all three SynGR datasets, but costs $1.27$--$1.28\times$ native latency versus $1.16$--$1.17\times$ for one-shot repair. The 95\% paired intervals for Full minus one-shot are $[-0.0003,0.0018]$, $[-0.0002,0.0016]$, and $[-0.0003,0.0013]$ on Instruments, Arts, and Games. All include zero, as does the equal-dataset aggregate. Additional refreshed rounds are therefore an evaluated refinement option whose incremental benefit remains statistically unresolved; one-shot is a lower-latency alternative.

\begin{figure}[!t]
  \centering
  \includegraphics[width=\columnwidth]{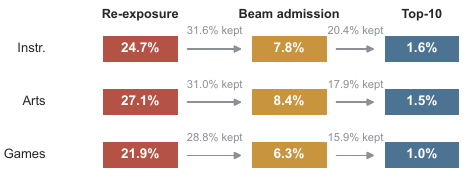}
  \caption{Candidate attrition on SynGR. Box percentages use the full blind cohort as denominator. Arrow percentages show retention from the preceding stage. Re-exposure alone does not ensure native beam admission or fused Top-10 retrieval.}
  \Description{Three dataset rows show candidate retention from legal re-exposure through beam admission to fused Top-10.}
  \label{fig:attrition}
\end{figure}

On SynGR, 60.4--68.9\% of successful rescues come from outside the original four-way width-20 union and are therefore inaccessible to fixed-union reranking. Let $\mathcal M_{20}$ denote Native-$B20$ misses and $\mathcal M_{\mathrm{blind}}\subset\mathcal M_{20}$ those whose targets lie outside all four beams. Figure~\ref{fig:attrition} traces this blind cohort: \method{} re-exposes 21.9--27.1\% of targets, 6.3--8.4\% survive native rescoring and beam truncation, and 1.0--1.6\% enter fused Top-10. All rates use the full blind cohort as denominator. Re-exposure does not guarantee retrieval: native scoring, truncation, and fusion remain bottlenecks. These stages are fixed to isolate candidate revision; the funnel alone cannot distinguish score misalignment from candidate-quality limitations.

\subsection{Mechanism and Selectivity}
\begin{table}[!tb]
\centering
\caption{Mechanism analysis on SynGR/Arts. Trigger/Rescue/Harm are user percentages; oracle rows are offline diagnostic ceilings, not deployable methods.}
\label{tab:mechanism}
\footnotesize
\setlength{\tabcolsep}{1.7pt}
\renewcommand{\arraystretch}{1.03}
\begin{tabular}{lrrrrr}
\toprule
Variant & H@10 & N@10 & Trigger & Rescue & Harm\\
\midrule
\GeneratedTableFourRows
\bottomrule
\end{tabular}
\end{table}
Table~\ref{tab:mechanism} separates the method's dependencies. Parameter-free PoE recovers 0.0037 of the full 0.0058 NDCG@10 gain, showing that reciprocal route evidence is useful before adding learned suffix capacity. Natural-only training remains effective but loses 0.0013 NDCG, so structured corruption broadens supervision without replacing natural errors. An identical-capacity self-only repairer retains 31\% of the full NDCG gain, while shuffled reciprocal evidence nearly returns to native. Replacing first-error localization with global minimum confidence or changing only one token also degrades quality. Always-revise disables every KEEP condition and forces one revision for every user; it increases harm from 0.15\% to 0.67\% despite finding more rescues.

\begin{figure}[!t]
\centering
\includegraphics[width=\columnwidth]{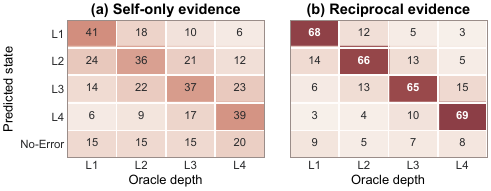}
\caption{SynGR/Arts localization. Columns condition on oracle depth and sum to 100\%; rows include all locator outputs, including No-Error.}
\Description{Two column-normalized heatmaps compare self-only and reciprocal evidence. Reciprocal evidence forms a substantially darker diagonal and assigns less mass to No-Error at every oracle depth.}
\label{fig:localization-map}
\end{figure}

Figure~\ref{fig:localization-map} conditions on oracle first-divergence depth and includes every locator output. Reciprocal evidence concentrates more mass on the correct depth and reduces erroneous No-Error predictions.

\begin{figure}[t]
\centering
\includegraphics[width=\columnwidth]{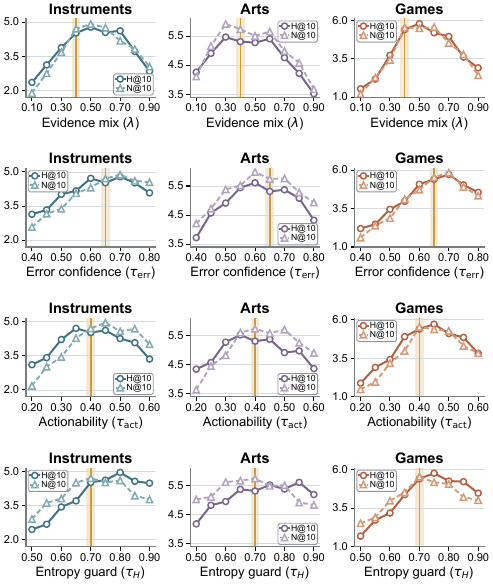}
\caption{One-factor sensitivity: relative H@10/NDCG@10 gains around validation-frozen defaults (amber bands). Vertical ranges are fixed within dataset columns.}
\Description{A four-by-three grid sweeps evidence mixture, error confidence, actionability, and entropy guard across Instruments, Arts, and Games, showing distinct metric trade-offs and nearby optima.}
\label{fig:sensitivity}
\end{figure}

Figure~\ref{fig:sensitivity} varies each control around one validation-frozen profile: $\lambda$ weights direct evidence, $\tau_{\mathrm{err}}$ requires credible localization, $\tau_{\mathrm{act}}$ requires a viable alternative, and $\tau_H$ rejects diffuse evidence. The oracle rows in Table~\ref{tab:mechanism} successively release localization, direction, and finite-search constraints to diagnose remaining headroom.

Dataset-specific sensitivity optima differ, although defaults remain near a robust region. Repair-width gains saturate near $K_{\mathrm{rep}}=20$: widening to 40 changes NDCG@10 by at most 0.0001 on all three SynGR datasets.

\begin{figure}[!t]
\centering
\includegraphics[width=\columnwidth]{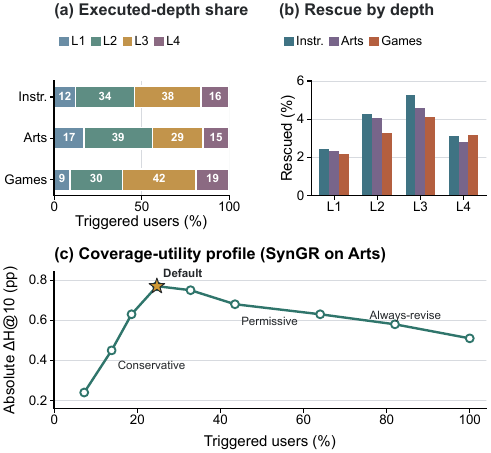}
\caption{SynGR selectivity: (a) depth shares among triggered users; (b) rescue rate among users triggered at each depth; (c) Arts coverage versus absolute H@10 gain in percentage points (star: default).}
\Description{Two upper panels show depth distributions and depth-conditioned rescue rates; a full-width lower panel shows the coverage-utility profile for SynGR on Arts.}
\label{fig:selective-diagnostics}
\end{figure}

\begin{table}[tb]
\centering
\caption{Paired intervention accounting (\%). Trigger/Rescue/Harm use all users; Keep conditions on native hits; Rescue $-$ Harm equals $\Delta$H@10 in points.}
\label{tab:safety}
\footnotesize
\setlength{\tabcolsep}{2.3pt}
\renewcommand{\arraystretch}{1.03}
\begin{tabular}{llrrrr}
\toprule
Backbone & Dataset & Trigger & Rescue & Harm & Keep\\
\midrule
\GeneratedTableFiveRows
\bottomrule
\end{tabular}
\end{table}

Table~\ref{tab:safety} reports all nine settings: \method{} triggers on 17.4--24.7\% of users, rescues 0.61--0.96\%, harms 0.08--0.16\%, and retains 98.95--99.26\% of native Top-10 hits. Rescue minus Harm equals the absolute H@10 change in percentage points. In Figure~\ref{fig:selective-diagnostics}, revision depths vary by dataset and net utility declines under broader intervention. Together with Always-revise, these results support selective repair rather than treating every disagreement as an error.

\section{Conclusion}
\method{} uses reciprocal critique, selective suffix revocation, and refreshed legal repair to revise hierarchical SID decoding while preserving native scoring and fusion. Across three frozen backbones and three Amazon categories, it yields \PlanningNDCGMinGain--\PlanningNDCGMaxGain{} relative NDCG@10 gains while retaining over 98.9\% of native Top-10 hits. Most successful SynGR rescues originate outside the fixed four-beam union. These results support reciprocal critique for revising candidate membership, while the incremental benefit of additional repair rounds remains unresolved.

\section*{Ethical Considerations}
This work uses public interaction benchmarks and introduces no new user data. Selective repair can inherit modality, popularity, and exposure biases and alter which users, providers, or catalog regions receive additional opportunities. Deployment therefore requires subgroup and provider audits and exposure monitoring; abstention does not by itself guarantee fairness or robustness.

\FloatBarrier
\bibliographystyle{ACM-Reference-Format}
\raggedbottom
\bibliography{references}

\end{document}

%% file: data/manuscript_results_macros.tex
\newcommand{\PlanningNDCGMinGain}{4.4\%}
\newcommand{\PlanningNDCGMaxGain}{5.7\%}
\newcommand{\PlanningNDCGMeanGain}{5.0\%}

%% file: data/generated_table2_full_rows.tex
\newcommand{\GeneratedUnifiedMainRows}{%
\rowcolor{TableGroup}\multicolumn{13}{l}{\textit{Published context from MACRec Table 2; not protocol-matched}}\\
BERT4Rec & 0.0856 & 0.1081 & 0.0667 & 0.0739 & 0.0697 & 0.0922 & 0.0502 & 0.0575 & 0.0426 & 0.0725 & 0.0270 & 0.0366\\
SASRec & 0.0946 & 0.1233 & 0.0654 & 0.0746 & 0.0951 & 0.1250 & 0.0610 & 0.0706 & 0.0587 & 0.0985 & 0.0333 & 0.0461\\
FDSA & 0.0987 & 0.1249 & 0.0775 & 0.0859 & 0.0832 & 0.1190 & 0.0583 & 0.0695 & 0.0614 & 0.0988 & 0.0389 & 0.0509\\
S3-Rec & 0.0937 & 0.1123 & 0.0693 & 0.0743 & 0.0739 & 0.1030 & 0.0511 & 0.0630 & 0.0527 & 0.0903 & 0.0351 & 0.0468\\
MISSRec & 0.1089 & 0.1361 & 0.0797 & 0.0880 & 0.1021 & 0.1321 & 0.0699 & 0.0815 & 0.0674 & 0.1048 & 0.0385 & 0.0499\\
P5-CID & 0.0839 & 0.1119 & 0.0678 & 0.0704 & 0.0713 & 0.0994 & 0.0607 & 0.0662 & 0.0532 & 0.0824 & 0.0331 & 0.0454\\
VIP5 & 0.0892 & 0.1071 & 0.0815 & 0.0872 & 0.0704 & 0.0959 & 0.0586 & 0.0635 & 0.0480 & 0.0758 & 0.0328 & 0.0418\\
TIGER & 0.1007 & 0.1221 & 0.0882 & 0.0950 & 0.0894 & 0.1167 & 0.0718 & 0.0806 & 0.0523 & 0.0857 & 0.0345 & 0.0453\\
\addlinespace[1.5pt]
\rowcolor{TableGroup}\multicolumn{13}{l}{\textit{Paired frozen-backbone comparisons under our common protocol}}\\
MQL4GRec Native & 0.1115 & 0.1375 & 0.0977 & 0.1060 & 0.1037 & 0.1327 & 0.0857 & 0.0950 & 0.0637 & 0.1033 & 0.0421 & 0.0548\\
\rowcolor{TableOurs} MQL4GRec $+\method{}$ & \textbf{0.1154} & \textbf{0.1438} & \textbf{0.1014} & \textbf{0.1110} & \textbf{0.1070} & \textbf{0.1385} & \textbf{0.0890} & \textbf{0.0996} & \textbf{0.0663} & \textbf{0.1087} & \textbf{0.0440} & \textbf{0.0578}\\
\textit{Gain (\%)} & \textcolor{GainTeal}{\textbf{+3.5\%}} & \textcolor{GainTeal}{\textbf{+4.6\%}} & \textcolor{GainTeal}{\textbf{+3.8\%}} & \textcolor{GainTeal}{\textbf{+4.7\%}} & \textcolor{GainTeal}{\textbf{+3.2\%}} & \textcolor{GainTeal}{\textbf{+4.4\%}} & \textcolor{GainTeal}{\textbf{+3.9\%}} & \textcolor{GainTeal}{\textbf{+4.8\%}} & \textcolor{GainTeal}{\textbf{+4.1\%}} & \textcolor{GainTeal}{\textbf{+5.2\%}} & \textcolor{GainTeal}{\textbf{+4.5\%}} & \textcolor{GainTeal}{\textbf{+5.5\%}}\\
\addlinespace[1pt]
MACRec Native & 0.1110 & 0.1363 & 0.0965 & 0.1046 & 0.1046 & 0.1329 & 0.0868 & 0.0953 & 0.0671 & 0.1078 & 0.0435 & 0.0565\\
\rowcolor{TableOurs} MACRec $+\method{}$ & \textbf{0.1148} & \textbf{0.1422} & \textbf{0.1001} & \textbf{0.1092} & \textbf{0.1078} & \textbf{0.1386} & \textbf{0.0899} & \textbf{0.0997} & \textbf{0.0697} & \textbf{0.1131} & \textbf{0.0454} & \textbf{0.0594}\\
\textit{Gain (\%)} & \textcolor{GainTeal}{\textbf{+3.4\%}} & \textcolor{GainTeal}{\textbf{+4.3\%}} & \textcolor{GainTeal}{\textbf{+3.7\%}} & \textcolor{GainTeal}{\textbf{+4.4\%}} & \textcolor{GainTeal}{\textbf{+3.1\%}} & \textcolor{GainTeal}{\textbf{+4.3\%}} & \textcolor{GainTeal}{\textbf{+3.6\%}} & \textcolor{GainTeal}{\textbf{+4.6\%}} & \textcolor{GainTeal}{\textbf{+3.9\%}} & \textcolor{GainTeal}{\textbf{+4.9\%}} & \textcolor{GainTeal}{\textbf{+4.4\%}} & \textcolor{GainTeal}{\textbf{+5.1\%}}\\
\addlinespace[1pt]
SynGR Native & 0.1321 & 0.1768 & 0.1045 & 0.1189 & 0.1145 & 0.1449 & 0.0919 & 0.1010 & 0.0702 & 0.1092 & 0.0471 & 0.0596\\
\rowcolor{TableOurs} SynGR $+\method{}$ & \textbf{0.1371} & \textbf{0.1848} & \textbf{0.1088} & \textbf{0.1245} & \textbf{0.1192} & \textbf{0.1526} & \textbf{0.0961} & \textbf{0.1068} & \textbf{0.0732} & \textbf{0.1151} & \textbf{0.0494} & \textbf{0.0629}\\
\textit{Gain (\%)} & \textcolor{GainTeal}{\textbf{+3.8\%}} & \textcolor{GainTeal}{\textbf{+4.5\%}} & \textcolor{GainTeal}{\textbf{+4.1\%}} & \textcolor{GainTeal}{\textbf{+4.7\%}} & \textcolor{GainTeal}{\textbf{+4.1\%}} & \textcolor{GainTeal}{\textbf{+5.3\%}} & \textcolor{GainTeal}{\textbf{+4.6\%}} & \textcolor{GainTeal}{\textbf{+5.7\%}} & \textcolor{GainTeal}{\textbf{+4.3\%}} & \textcolor{GainTeal}{\textbf{+5.4\%}} & \textcolor{GainTeal}{\textbf{+4.9\%}} & \textcolor{GainTeal}{\textbf{+5.5\%}}\\
}

%% file: data/generated_table3_panels.tex
\newcommand{\GeneratedTableThreeRows}{%
Decoder & \multicolumn{2}{c}{Instruments} & \multicolumn{2}{c}{Arts} & \multicolumn{2}{c}{Games} & Latency I/A/G\\
\cmidrule(lr){2-3}\cmidrule(lr){4-5}\cmidrule(lr){6-7}
& H@10 & N@10 & H@10 & N@10 & H@10 & N@10 & $\times$ native\\
\midrule
\multicolumn{8}{l}{\emph{SynGR beam-width and decoder frontier}}\\[-2pt]
Native $B20$ & 0.1768 & 0.1189 & 0.1449 & 0.1010 & 0.1092 & 0.0596 & 1.000/1.000/1.000\\
Native $B30$ & 0.1792 & 0.1201 & 0.1468 & 0.1021 & 0.1105 & 0.0604 & 1.108/1.116/1.086\\
Native $B40$ & 0.1806\textsuperscript{$\star$} & 0.1210\textsuperscript{$\star$} & 0.1482\textsuperscript{$\star$} & 0.1032\textsuperscript{$\star$} & 0.1116 & 0.0609 & 1.225/1.238/1.171\\
Native $B50$ & 0.1814 & 0.1216 & 0.1490 & 0.1038 & 0.1121\textsuperscript{$\star$} & 0.0613\textsuperscript{$\star$} & 1.348/1.361/1.248\\
Native $B60$ & 0.1819 & 0.1220 & 0.1495 & 0.1042 & 0.1125 & 0.0615 & 1.472/1.486/1.329\\
Four-way ensemble & 0.1807 & 0.1214 & 0.1490 & 0.1040 & 0.1111 & 0.0607 & 1.301/1.309/1.294\\
Train-matched reranker & 0.1826 & 0.1231 & 0.1508 & 0.1054 & 0.1136 & 0.0620 & 1.329/1.336/1.321\\
PoE repair & 0.1817 & 0.1224 & 0.1498 & 0.1047 & 0.1128 & 0.0617 & 1.128/1.139/1.124\\
PRM-guided prefix search & 0.1831 & 0.1235 & 0.1513 & 0.1057 & 0.1137 & 0.0622 & 1.252/1.263/1.246\\
One-shot repair & 0.1836 & 0.1238 & 0.1519 & 0.1061 & 0.1143 & 0.0624 & 1.164/1.174/1.158\\
\rowcolor{TableOurs} \method{} & \textbf{0.1848} & \textbf{0.1245} & \textbf{0.1526} & \textbf{0.1068} & \textbf{0.1151} & \textbf{0.0629} & 1.270/1.281/1.270\\
\midrule
\multicolumn{8}{l}{\emph{Backbone transfer of the measured-cost comparison}}\\[-2pt]
MQL4GRec Native $B20$ & 0.1375 & 0.1060 & 0.1327 & 0.0950 & 0.1033 & 0.0548 & 1.000/1.000/1.000\\
MQL4GRec Native $B^*$ & 0.1408 & 0.1081 & 0.1355 & 0.0970 & 0.1061 & 0.0561 & 1.234/1.241/1.238\\
\rowcolor{TableOurs} MQL4GRec $+\method{}$ & 0.1438 & 0.1110 & 0.1385 & 0.0996 & 0.1087 & 0.0578 & 1.268/1.274/1.263\\
MACRec Native $B20$ & 0.1363 & 0.1046 & 0.1329 & 0.0953 & 0.1078 & 0.0565 & 1.000/1.000/1.000\\
MACRec Native $B^*$ & 0.1394 & 0.1066 & 0.1357 & 0.0971 & 0.1105 & 0.0577 & 1.244/1.252/1.245\\
\rowcolor{TableOurs} MACRec $+\method{}$ & 0.1422 & 0.1092 & 0.1386 & 0.0997 & 0.1131 & 0.0594 & 1.279/1.286/1.273\\
}

%% file: data/generated_table4_rows.tex
\newcommand{\GeneratedTableFourRows}{%
Native & 0.1449 & 0.1010 & 0.0 & 0.00 & 0.00\\
\rowcolor{TableOurs} Full \method{} & \textbf{0.1526} & \textbf{0.1068} & 24.7 & 0.92 & 0.15\\
Natural-only training & 0.1510 & 0.1055 & 23.8 & 0.80 & 0.19\\
Self-only evidence & 0.1478 & 0.1028 & 19.4 & 0.47 & 0.18\\
Shuffled reciprocal evidence & 0.1461 & 0.1018 & 16.8 & 0.29 & 0.17\\
PoE repair & 0.1498 & 0.1047 & 24.7 & 0.70 & 0.21\\
Lowest-confidence locator & 0.1485 & 0.1035 & 22.4 & 0.57 & 0.21\\
Token-only replacement & 0.1492 & 0.1040 & 24.5 & 0.66 & 0.23\\
Always-revise & 0.1500 & 0.1043 & 100.0 & 1.18 & 0.67\\
\midrule
Oracle first-error level & 0.1549 & 0.1086 & -- & -- & --\\
$+$ correct child & 0.1572 & 0.1105 & -- & -- & --\\
$+$ wider repair budget & 0.1608 & 0.1135 & -- & -- & --\\
}

%% file: data/generated_table5_rows.tex
\newcommand{\GeneratedTableFiveRows}{%
\multirow{3}{*}{MQL4GRec} & Instr. & 20.5 & 0.75 & 0.12 & 99.13\\
 & Arts & 22.8 & 0.72 & 0.14 & 98.95\\
 & Games & 17.4 & 0.62 & 0.08 & 99.23\\
\cmidrule(lr){1-6}
\multirow{3}{*}{MACRec} & Instr. & 21.1 & 0.71 & 0.12 & 99.12\\
 & Arts & 23.3 & 0.70 & 0.13 & 99.02\\
 & Games & 18.1 & 0.61 & 0.08 & 99.26\\
\cmidrule(lr){1-6}
\multirow{3}{*}{SynGR} & Instr. & 22.6 & 0.96 & 0.16 & 99.10\\
 & Arts & 24.7 & 0.92 & 0.15 & 98.96\\
 & Games & 19.4 & 0.68 & 0.09 & 99.18\\
}

%% file: sigconf.bbl

\begin{thebibliography}{61}


\ifx \showCODEN    \undefined \def \showCODEN     #1{\unskip}     \fi
\ifx \showISBNx    \undefined \def \showISBNx     #1{\unskip}     \fi
\ifx \showISBNxiii \undefined \def \showISBNxiii  #1{\unskip}     \fi
\ifx \showISSN     \undefined \def \showISSN      #1{\unskip}     \fi
\ifx \showLCCN     \undefined \def \showLCCN      #1{\unskip}     \fi
\ifx \shownote     \undefined \def \shownote      #1{#1}          \fi
\ifx \showarticletitle \undefined \def \showarticletitle #1{#1}   \fi
\ifx \showURL      \undefined \def \showURL       {\relax}        \fi
\providecommand\bibfield[2]{#2}
\providecommand\bibinfo[2]{#2}
\providecommand\natexlab[1]{#1}
\providecommand\showeprint[2][]{arXiv:#2}
\makeatletter
\@ifundefined{NAT@parse@date}{}{\let\NAT@parse@date@orig\NAT@parse@date}
\@ifundefined{NAT@parse@date}{}{\def\NAT@parse@date#1#2#3#4#5#6@@{\NAT@parse@date@orig#1#2#3#4#5#6@@\def\NAT@tempyear{0000}\def\NAT@tempexlab{{?}}\ifx\NAT@year\NAT@tempyear\ifx\NAT@exlab\NAT@tempexlab\def\NAT@date{[n.\,d.]}\else\edef\NAT@date{[n.\,d.]\NAT@exlab}\fi\fi}}
\makeatother

\bibitem[Anderson et~al\mbox{.}(2017)]%
        {anderson2017constrainedcaptioning}
\bibfield{author}{\bibinfo{person}{Peter Anderson}, \bibinfo{person}{Basura
  Fernando}, \bibinfo{person}{Mark Johnson}, {and} \bibinfo{person}{Stephen
  Gould}.} \bibinfo{year}{2017}\natexlab{}.
\newblock \showarticletitle{Guided Open Vocabulary Image Captioning with
  Constrained Beam Search}. In \bibinfo{booktitle}{\emph{Proceedings of the
  2017 Conference on Empirical Methods in Natural Language Processing}}.
  \bibinfo{pages}{936--945}.
\newblock
\href{https://doi.org/10.18653/v1/D17-1098}{doi:\nolinkurl{10.18653/v1/D17-1098}}


\bibitem[Austin et~al\mbox{.}(2021)]%
        {austin2021d3pm}
\bibfield{author}{\bibinfo{person}{Jacob Austin}, \bibinfo{person}{Daniel~D.
  Johnson}, \bibinfo{person}{Jonathan Ho}, \bibinfo{person}{Daniel Tarlow},
  {and} \bibinfo{person}{Rianne van~den Berg}.}
  \bibinfo{year}{2021}\natexlab{}.
\newblock \showarticletitle{Structured Denoising Diffusion Models in Discrete
  State-Spaces}. In \bibinfo{booktitle}{\emph{Advances in Neural Information
  Processing Systems}}, Vol.~\bibinfo{volume}{34}.
\newblock


\bibitem[Bartlett and Wegkamp(2008)]%
        {bartlett2008reject}
\bibfield{author}{\bibinfo{person}{Peter~L. Bartlett} {and}
  \bibinfo{person}{Marten~H. Wegkamp}.} \bibinfo{year}{2008}\natexlab{}.
\newblock \showarticletitle{Classification with a Reject Option Using a Hinge
  Loss}.
\newblock \bibinfo{journal}{\emph{Journal of Machine Learning Research}}
  \bibinfo{volume}{9} (\bibinfo{year}{2008}), \bibinfo{pages}{1823--1840}.
\newblock


\bibitem[Cattelan and Silva(2024)]%
        {cattelan2024confidence}
\bibfield{author}{\bibinfo{person}{Lu{\'\i}s~Felipe Cattelan} {and}
  \bibinfo{person}{Danilo Silva}.} \bibinfo{year}{2024}\natexlab{}.
\newblock \showarticletitle{How to Fix a Broken Confidence Estimator:
  Evaluating Post-hoc Methods for Selective Classification with Deep Neural
  Networks}. In \bibinfo{booktitle}{\emph{Proceedings of the Fortieth
  Conference on Uncertainty in Artificial Intelligence}}
  \emph{(\bibinfo{series}{Proceedings of Machine Learning Research},
  Vol.~\bibinfo{volume}{244})}. \bibinfo{publisher}{PMLR},
  \bibinfo{pages}{547--584}.
\newblock


\bibitem[Chen et~al\mbox{.}(2026)]%
        {chen2026syngr}
\bibfield{author}{\bibinfo{person}{Wei Chen}, \bibinfo{person}{Xingyu Guo},
  \bibinfo{person}{Shuang Li}, \bibinfo{person}{Fuwei Zhang},
  \bibinfo{person}{Meng Yuan}, \bibinfo{person}{Jing Fan},
  \bibinfo{person}{Zhao Zhang}, \bibinfo{person}{Deqing Wang}, {and}
  \bibinfo{person}{Fuzhen Zhuang}.} \bibinfo{year}{2026}\natexlab{}.
\newblock \showarticletitle{{SynGR}: Unleashing the Potential of Cross-Modal
  Synergy for Generative Recommendation}. In
  \bibinfo{booktitle}{\emph{Proceedings of the 43rd International Conference on
  Machine Learning}} \emph{(\bibinfo{series}{Proceedings of Machine Learning
  Research}, Vol.~\bibinfo{volume}{306})}. \bibinfo{publisher}{PMLR},
  \bibinfo{pages}{14377--14391}.
\newblock
\urldef\tempurl%
\url{https://proceedings.mlr.press/v306/chen26ak.html}
\showURL{%
\tempurl}


\bibitem[Deldjoo et~al\mbox{.}(2022)]%
        {deldjoo2022multimedia}
\bibfield{author}{\bibinfo{person}{Yashar Deldjoo}, \bibinfo{person}{Markus
  Schedl}, \bibinfo{person}{Bal{\'a}zs Hidasi}, \bibinfo{person}{Yinwei Wei},
  {and} \bibinfo{person}{Xiangnan He}.} \bibinfo{year}{2022}\natexlab{}.
\newblock \showarticletitle{Multimedia Recommender Systems: Algorithms and
  Challenges}.
\newblock In \bibinfo{booktitle}{\emph{Recommender Systems Handbook}}.
  \bibinfo{publisher}{Springer}, \bibinfo{pages}{973--1014}.
\newblock
\href{https://doi.org/10.1007/978-1-0716-2197-4_25}{doi:\nolinkurl{10.1007/978-1-0716-2197-4_25}}


\bibitem[Geifman and El-Yaniv(2017)]%
        {geifman2017selective}
\bibfield{author}{\bibinfo{person}{Yonatan Geifman} {and} \bibinfo{person}{Ran
  El-Yaniv}.} \bibinfo{year}{2017}\natexlab{}.
\newblock \showarticletitle{Selective Classification for Deep Neural Networks}.
  In \bibinfo{booktitle}{\emph{Advances in Neural Information Processing
  Systems}}, Vol.~\bibinfo{volume}{30}. \bibinfo{pages}{4878--4887}.
\newblock


\bibitem[Geifman and El-Yaniv(2019)]%
        {geifman2019selectivenet}
\bibfield{author}{\bibinfo{person}{Yonatan Geifman} {and} \bibinfo{person}{Ran
  El-Yaniv}.} \bibinfo{year}{2019}\natexlab{}.
\newblock \showarticletitle{{SelectiveNet}: A Deep Neural Network with an
  Integrated Reject Option}. In \bibinfo{booktitle}{\emph{Proceedings of the
  36th International Conference on Machine Learning}}
  \emph{(\bibinfo{series}{Proceedings of Machine Learning Research},
  Vol.~\bibinfo{volume}{97})}. \bibinfo{pages}{2151--2159}.
\newblock


\bibitem[Geng et~al\mbox{.}(2022)]%
        {geng2022p5}
\bibfield{author}{\bibinfo{person}{Shijie Geng}, \bibinfo{person}{Shuchang
  Liu}, \bibinfo{person}{Zuohui Fu}, \bibinfo{person}{Yingqiang Ge}, {and}
  \bibinfo{person}{Yongfeng Zhang}.} \bibinfo{year}{2022}\natexlab{}.
\newblock \showarticletitle{Recommendation as Language Processing ({RLP}): A
  Unified Pretrain, Personalized Prompt and Predict Paradigm ({P5})}. In
  \bibinfo{booktitle}{\emph{Proceedings of the 16th ACM Conference on
  Recommender Systems}}. \bibinfo{pages}{299--315}.
\newblock
\href{https://doi.org/10.1145/3523227.3546767}{doi:\nolinkurl{10.1145/3523227.3546767}}


\bibitem[Geng et~al\mbox{.}(2023)]%
        {geng2023vip5}
\bibfield{author}{\bibinfo{person}{Shijie Geng}, \bibinfo{person}{Juntao Tan},
  \bibinfo{person}{Shuchang Liu}, \bibinfo{person}{Zuohui Fu}, {and}
  \bibinfo{person}{Yongfeng Zhang}.} \bibinfo{year}{2023}\natexlab{}.
\newblock \showarticletitle{{VIP5}: Towards Multimodal Foundation Models for
  Recommendation}. In \bibinfo{booktitle}{\emph{Findings of the Association for
  Computational Linguistics: EMNLP 2023}}. \bibinfo{publisher}{Association for
  Computational Linguistics}, \bibinfo{pages}{9606--9620}.
\newblock
\href{https://doi.org/10.18653/v1/2023.findings-emnlp.644}{doi:\nolinkurl{10.18653/v1/2023.findings-emnlp.644}}


\bibitem[Gou et~al\mbox{.}(2024)]%
        {gou2024critic}
\bibfield{author}{\bibinfo{person}{Zhibin Gou}, \bibinfo{person}{Zhihong Shao},
  \bibinfo{person}{Yeyun Gong}, \bibinfo{person}{Yelong Shen},
  \bibinfo{person}{Yujiu Yang}, \bibinfo{person}{Nan Duan}, {and}
  \bibinfo{person}{Weizhu Chen}.} \bibinfo{year}{2024}\natexlab{}.
\newblock \showarticletitle{{CRITIC}: Large Language Models Can Self-Correct
  with Tool-Interactive Critiquing}. In \bibinfo{booktitle}{\emph{International
  Conference on Learning Representations}}.
\newblock


\bibitem[Guo et~al\mbox{.}(2026)]%
        {guo2026promise}
\bibfield{author}{\bibinfo{person}{Chengcheng Guo}, \bibinfo{person}{Kuo Cai},
  \bibinfo{person}{Yu Zhou}, \bibinfo{person}{Qiang Luo},
  \bibinfo{person}{Ruiming Tang}, \bibinfo{person}{Han Li},
  \bibinfo{person}{Kun Gai}, {and} \bibinfo{person}{Guorui Zhou}.}
  \bibinfo{year}{2026}\natexlab{}.
\newblock \showarticletitle{{PROMISE}: Process Reward Models Unlock Test-Time
  Scaling Laws in Generative Recommendations}.
\newblock \bibinfo{journal}{\emph{CoRR}}  \bibinfo{volume}{abs/2601.04674}
  (\bibinfo{year}{2026}).
\newblock
\urldef\tempurl%
\url{https://arxiv.org/abs/2601.04674}
\showURL{%
\tempurl}


\bibitem[Guo et~al\mbox{.}(2017)]%
        {guo2017calibration}
\bibfield{author}{\bibinfo{person}{Chuan Guo}, \bibinfo{person}{Geoff Pleiss},
  \bibinfo{person}{Yu Sun}, {and} \bibinfo{person}{Kilian~Q. Weinberger}.}
  \bibinfo{year}{2017}\natexlab{}.
\newblock \showarticletitle{On Calibration of Modern Neural Networks}. In
  \bibinfo{booktitle}{\emph{Proceedings of the 34th International Conference on
  Machine Learning}} \emph{(\bibinfo{series}{Proceedings of Machine Learning
  Research}, Vol.~\bibinfo{volume}{70})}. \bibinfo{pages}{1321--1330}.
\newblock


\bibitem[He et~al\mbox{.}(2023)]%
        {he2023diffusionbert}
\bibfield{author}{\bibinfo{person}{Zhengfu He}, \bibinfo{person}{Tianxiang
  Sun}, \bibinfo{person}{Qiong Tang}, \bibinfo{person}{Kuanning Wang},
  \bibinfo{person}{Xuanjing Huang}, {and} \bibinfo{person}{Xipeng Qiu}.}
  \bibinfo{year}{2023}\natexlab{}.
\newblock \showarticletitle{{DiffusionBERT}: Improving Generative Masked
  Language Models with Diffusion Models}. In
  \bibinfo{booktitle}{\emph{Proceedings of the 61st Annual Meeting of the
  Association for Computational Linguistics}}. \bibinfo{pages}{4521--4534}.
\newblock
\href{https://doi.org/10.18653/v1/2023.acl-long.248}{doi:\nolinkurl{10.18653/v1/2023.acl-long.248}}


\bibitem[Hokamp and Liu(2017)]%
        {hokamp2017gridbeam}
\bibfield{author}{\bibinfo{person}{Chris Hokamp} {and} \bibinfo{person}{Qun
  Liu}.} \bibinfo{year}{2017}\natexlab{}.
\newblock \showarticletitle{Lexically Constrained Decoding for Sequence
  Generation Using Grid Beam Search}. In \bibinfo{booktitle}{\emph{Proceedings
  of the 55th Annual Meeting of the Association for Computational
  Linguistics}}. \bibinfo{pages}{1535--1546}.
\newblock
\href{https://doi.org/10.18653/v1/P17-1141}{doi:\nolinkurl{10.18653/v1/P17-1141}}


\bibitem[Hua et~al\mbox{.}(2023)]%
        {hua2023itemids}
\bibfield{author}{\bibinfo{person}{Wenyue Hua}, \bibinfo{person}{Shuyuan Xu},
  \bibinfo{person}{Yingqiang Ge}, {and} \bibinfo{person}{Yongfeng Zhang}.}
  \bibinfo{year}{2023}\natexlab{}.
\newblock \showarticletitle{How to Index Item {IDs} for Recommendation
  Foundation Models}. In \bibinfo{booktitle}{\emph{Proceedings of the Annual
  International ACM SIGIR Conference on Research and Development in Information
  Retrieval in the Asia Pacific Region}}. \bibinfo{pages}{195--204}.
\newblock
\href{https://doi.org/10.1145/3624918.3625339}{doi:\nolinkurl{10.1145/3624918.3625339}}


\bibitem[Huang et~al\mbox{.}(2017)]%
        {huang2017optimalbeam}
\bibfield{author}{\bibinfo{person}{Liang Huang}, \bibinfo{person}{Kai Zhao},
  {and} \bibinfo{person}{Mingbo Ma}.} \bibinfo{year}{2017}\natexlab{}.
\newblock \showarticletitle{When to Finish? Optimal Beam Search for Neural Text
  Generation (modulo beam size)}. In \bibinfo{booktitle}{\emph{Proceedings of
  the 2017 Conference on Empirical Methods in Natural Language Processing}}.
  \bibinfo{pages}{2134--2139}.
\newblock
\href{https://doi.org/10.18653/v1/D17-1227}{doi:\nolinkurl{10.18653/v1/D17-1227}}


\bibitem[Jiang et~al\mbox{.}(2018)]%
        {jiang2018trust}
\bibfield{author}{\bibinfo{person}{Heinrich Jiang}, \bibinfo{person}{Been Kim},
  \bibinfo{person}{Melody~Y. Guan}, {and} \bibinfo{person}{Maya~R. Gupta}.}
  \bibinfo{year}{2018}\natexlab{}.
\newblock \showarticletitle{To Trust or Not to Trust a Classifier}. In
  \bibinfo{booktitle}{\emph{Advances in Neural Information Processing
  Systems}}, Vol.~\bibinfo{volume}{31}. \bibinfo{pages}{5546--5557}.
\newblock


\bibitem[Kang and McAuley(2018)]%
        {kang2018sasrec}
\bibfield{author}{\bibinfo{person}{Wang-Cheng Kang} {and}
  \bibinfo{person}{Julian~J. McAuley}.} \bibinfo{year}{2018}\natexlab{}.
\newblock \showarticletitle{Self-Attentive Sequential Recommendation}. In
  \bibinfo{booktitle}{\emph{2018 IEEE International Conference on Data
  Mining}}. \bibinfo{pages}{197--206}.
\newblock
\href{https://doi.org/10.1109/ICDM.2018.00035}{doi:\nolinkurl{10.1109/ICDM.2018.00035}}


\bibitem[Lee et~al\mbox{.}(2018)]%
        {lee2018iterative}
\bibfield{author}{\bibinfo{person}{Jason Lee}, \bibinfo{person}{Elman
  Mansimov}, {and} \bibinfo{person}{Kyunghyun Cho}.}
  \bibinfo{year}{2018}\natexlab{}.
\newblock \showarticletitle{Deterministic Non-Autoregressive Neural Sequence
  Modeling by Iterative Refinement}. In \bibinfo{booktitle}{\emph{Proceedings
  of the 2018 Conference on Empirical Methods in Natural Language Processing}}.
  \bibinfo{pages}{1173--1182}.
\newblock
\href{https://doi.org/10.18653/v1/D18-1149}{doi:\nolinkurl{10.18653/v1/D18-1149}}


\bibitem[Lezama et~al\mbox{.}(2022)]%
        {lezama2022tokencritic}
\bibfield{author}{\bibinfo{person}{Jos{\'e} Lezama}, \bibinfo{person}{Huiwen
  Chang}, \bibinfo{person}{Lu Jiang}, {and} \bibinfo{person}{Irfan Essa}.}
  \bibinfo{year}{2022}\natexlab{}.
\newblock \showarticletitle{Improved Masked Image Generation with
  Token-Critic}. In \bibinfo{booktitle}{\emph{European Conference on Computer
  Vision}}. \bibinfo{pages}{70--86}.
\newblock


\bibitem[Li et~al\mbox{.}(2022)]%
        {li2022diffusionlm}
\bibfield{author}{\bibinfo{person}{Xiang~Lisa Li}, \bibinfo{person}{John
  Thickstun}, \bibinfo{person}{Ishaan Gulrajani}, \bibinfo{person}{Percy
  Liang}, {and} \bibinfo{person}{Tatsunori~B. Hashimoto}.}
  \bibinfo{year}{2022}\natexlab{}.
\newblock \showarticletitle{Diffusion-{LM} Improves Controllable Text
  Generation}. In \bibinfo{booktitle}{\emph{Advances in Neural Information
  Processing Systems}}, Vol.~\bibinfo{volume}{35}. \bibinfo{pages}{4328--4343}.
\newblock


\bibitem[Li et~al\mbox{.}(2023)]%
        {li2023minder}
\bibfield{author}{\bibinfo{person}{Yongqi Li}, \bibinfo{person}{Nan Yang},
  \bibinfo{person}{Liang Wang}, \bibinfo{person}{Furu Wei}, {and}
  \bibinfo{person}{Wenjie Li}.} \bibinfo{year}{2023}\natexlab{}.
\newblock \showarticletitle{Multiview Identifiers Enhanced Generative
  Retrieval}. In \bibinfo{booktitle}{\emph{Proceedings of the 61st Annual
  Meeting of the Association for Computational Linguistics}}.
  \bibinfo{pages}{6636--6648}.
\newblock
\href{https://doi.org/10.18653/v1/2023.acl-long.366}{doi:\nolinkurl{10.18653/v1/2023.acl-long.366}}


\bibitem[Li et~al\mbox{.}(2024)]%
        {li2024alignrec}
\bibfield{author}{\bibinfo{person}{Yang Li}, \bibinfo{person}{Qi'ao Zhao},
  \bibinfo{person}{Chen Lin}, \bibinfo{person}{Jinsong Su}, {and}
  \bibinfo{person}{Zhilin Zhang}.} \bibinfo{year}{2024}\natexlab{}.
\newblock \showarticletitle{Who To Align With: Feedback-Oriented Multi-Modal
  Alignment in Recommendation Systems}. In
  \bibinfo{booktitle}{\emph{Proceedings of the 47th International ACM SIGIR
  Conference on Research and Development in Information Retrieval}}.
  \bibinfo{pages}{667--676}.
\newblock
\href{https://doi.org/10.1145/3626772.3657829}{doi:\nolinkurl{10.1145/3626772.3657829}}


\bibitem[Lightman et~al\mbox{.}(2024)]%
        {lightman2024verify}
\bibfield{author}{\bibinfo{person}{Hunter Lightman}, \bibinfo{person}{Vineet
  Kosaraju}, \bibinfo{person}{Yuri Burda}, \bibinfo{person}{Harrison Edwards},
  \bibinfo{person}{Bowen Baker}, \bibinfo{person}{Teddy Lee},
  \bibinfo{person}{Jan Leike}, \bibinfo{person}{John Schulman},
  \bibinfo{person}{Ilya Sutskever}, {and} \bibinfo{person}{Karl Cobbe}.}
  \bibinfo{year}{2024}\natexlab{}.
\newblock \showarticletitle{Let's Verify Step by Step}. In
  \bibinfo{booktitle}{\emph{International Conference on Learning
  Representations}}.
\newblock


\bibitem[Liu et~al\mbox{.}(2019)]%
        {liuziyin2019deepgamblers}
\bibfield{author}{\bibinfo{person}{Ziyin Liu}, \bibinfo{person}{Zhikang Wang},
  \bibinfo{person}{Paul~Pu Liang}, \bibinfo{person}{Ruslan Salakhutdinov},
  \bibinfo{person}{Louis-Philippe Morency}, {and} \bibinfo{person}{Masahito
  Ueda}.} \bibinfo{year}{2019}\natexlab{}.
\newblock \showarticletitle{Deep Gamblers: Learning to Abstain with Portfolio
  Theory}. In \bibinfo{booktitle}{\emph{Advances in Neural Information
  Processing Systems}}, Vol.~\bibinfo{volume}{32}.
  \bibinfo{pages}{10622--10632}.
\newblock


\bibitem[Lou et~al\mbox{.}(2024)]%
        {lou2024sedd}
\bibfield{author}{\bibinfo{person}{Aaron Lou}, \bibinfo{person}{Chenlin Meng},
  {and} \bibinfo{person}{Stefano Ermon}.} \bibinfo{year}{2024}\natexlab{}.
\newblock \showarticletitle{Discrete Diffusion Modeling by Estimating the
  Ratios of the Data Distribution}. In \bibinfo{booktitle}{\emph{Proceedings of
  the 41st International Conference on Machine Learning}}
  \emph{(\bibinfo{series}{Proceedings of Machine Learning Research},
  Vol.~\bibinfo{volume}{235})}. \bibinfo{pages}{32819--32848}.
\newblock


\bibitem[Lu et~al\mbox{.}(2022)]%
        {lu2022neurologica}
\bibfield{author}{\bibinfo{person}{Ximing Lu}, \bibinfo{person}{Sean Welleck},
  \bibinfo{person}{Peter West}, \bibinfo{person}{Liwei Jiang},
  \bibinfo{person}{Jungo Kasai}, \bibinfo{person}{Daniel Khashabi},
  \bibinfo{person}{Ronan Le~Bras}, \bibinfo{person}{Lianhui Qin},
  \bibinfo{person}{Youngjae Yu}, \bibinfo{person}{Rowan Zellers},
  \bibinfo{person}{Noah~A. Smith}, {and} \bibinfo{person}{Yejin Choi}.}
  \bibinfo{year}{2022}\natexlab{}.
\newblock \showarticletitle{{NeuroLogic A*esque} Decoding: Constrained Text
  Generation with Lookahead Heuristics}. In
  \bibinfo{booktitle}{\emph{Proceedings of NAACL-HLT}}.
  \bibinfo{pages}{780--799}.
\newblock
\href{https://doi.org/10.18653/v1/2022.naacl-main.57}{doi:\nolinkurl{10.18653/v1/2022.naacl-main.57}}


\bibitem[Lu et~al\mbox{.}(2021)]%
        {lu2021neurologic}
\bibfield{author}{\bibinfo{person}{Ximing Lu}, \bibinfo{person}{Peter West},
  \bibinfo{person}{Rowan Zellers}, \bibinfo{person}{Ronan Le~Bras},
  \bibinfo{person}{Chandra Bhagavatula}, {and} \bibinfo{person}{Yejin Choi}.}
  \bibinfo{year}{2021}\natexlab{}.
\newblock \showarticletitle{{NeuroLogic} Decoding: (Un)supervised Neural Text
  Generation with Predicate Logic Constraints}. In
  \bibinfo{booktitle}{\emph{Proceedings of NAACL-HLT}}.
  \bibinfo{pages}{4288--4299}.
\newblock
\href{https://doi.org/10.18653/v1/2021.naacl-main.339}{doi:\nolinkurl{10.18653/v1/2021.naacl-main.339}}


\bibitem[Mallinson et~al\mbox{.}(2020)]%
        {mallinson2020felix}
\bibfield{author}{\bibinfo{person}{Jonathan Mallinson},
  \bibinfo{person}{Aliaksei Severyn}, \bibinfo{person}{Eric Malmi}, {and}
  \bibinfo{person}{Guillermo Garrido}.} \bibinfo{year}{2020}\natexlab{}.
\newblock \showarticletitle{{FELIX}: Flexible Text Editing Through Tagging and
  Insertion}. In \bibinfo{booktitle}{\emph{Findings of the Association for
  Computational Linguistics: EMNLP 2020}}. \bibinfo{pages}{1244--1255}.
\newblock
\href{https://doi.org/10.18653/v1/2020.findings-emnlp.111}{doi:\nolinkurl{10.18653/v1/2020.findings-emnlp.111}}


\bibitem[Malmi et~al\mbox{.}(2019)]%
        {malmi2019lasertagger}
\bibfield{author}{\bibinfo{person}{Eric Malmi}, \bibinfo{person}{Sebastian
  Krause}, \bibinfo{person}{Sascha Rothe}, \bibinfo{person}{Daniil Mirylenka},
  {and} \bibinfo{person}{Aliaksei Severyn}.} \bibinfo{year}{2019}\natexlab{}.
\newblock \showarticletitle{Encode, Tag, Realize: High-Precision Text Editing}.
  In \bibinfo{booktitle}{\emph{Proceedings of EMNLP-IJCNLP}}.
  \bibinfo{pages}{5053--5064}.
\newblock
\href{https://doi.org/10.18653/v1/D19-1510}{doi:\nolinkurl{10.18653/v1/D19-1510}}


\bibitem[Meister et~al\mbox{.}(2020)]%
        {meister2020beamquestion}
\bibfield{author}{\bibinfo{person}{Clara Meister}, \bibinfo{person}{Ryan
  Cotterell}, {and} \bibinfo{person}{Tim Vieira}.}
  \bibinfo{year}{2020}\natexlab{}.
\newblock \showarticletitle{If Beam Search Is the Answer, What Was the
  Question?}. In \bibinfo{booktitle}{\emph{Proceedings of the 2020 Conference
  on Empirical Methods in Natural Language Processing}}.
  \bibinfo{pages}{2173--2185}.
\newblock
\href{https://doi.org/10.18653/v1/2020.emnlp-main.170}{doi:\nolinkurl{10.18653/v1/2020.emnlp-main.170}}


\bibitem[Mu et~al\mbox{.}(2026)]%
        {mu2026mdgr}
\bibfield{author}{\bibinfo{person}{Lingyu Mu}, \bibinfo{person}{Hao Deng},
  \bibinfo{person}{Haibo Xing}, \bibinfo{person}{Jinxin Hu},
  \bibinfo{person}{Yu Zhang}, \bibinfo{person}{Xiaoyi Zeng}, {and}
  \bibinfo{person}{Jing Zhang}.} \bibinfo{year}{2026}\natexlab{}.
\newblock \showarticletitle{Masked Diffusion Generative Recommendation}.
\newblock \bibinfo{journal}{\emph{CoRR}}  \bibinfo{volume}{abs/2601.19501}
  (\bibinfo{year}{2026}).
\newblock
\urldef\tempurl%
\url{https://arxiv.org/abs/2601.19501}
\showURL{%
\tempurl}


\bibitem[Ni et~al\mbox{.}(2019)]%
        {ni2019justifying}
\bibfield{author}{\bibinfo{person}{Jianmo Ni}, \bibinfo{person}{Jiacheng Li},
  {and} \bibinfo{person}{Julian McAuley}.} \bibinfo{year}{2019}\natexlab{}.
\newblock \showarticletitle{Justifying Recommendations using Distantly-Labeled
  Reviews and Fine-Grained Aspects}. In \bibinfo{booktitle}{\emph{Proceedings
  of EMNLP-IJCNLP}}. \bibinfo{pages}{188--197}.
\newblock
\href{https://doi.org/10.18653/v1/D19-1018}{doi:\nolinkurl{10.18653/v1/D19-1018}}


\bibitem[Post and Vilar(2018)]%
        {post2018dynamicbeam}
\bibfield{author}{\bibinfo{person}{Matt Post} {and} \bibinfo{person}{David
  Vilar}.} \bibinfo{year}{2018}\natexlab{}.
\newblock \showarticletitle{Fast Lexically Constrained Decoding with Dynamic
  Beam Allocation for Neural Machine Translation}. In
  \bibinfo{booktitle}{\emph{Proceedings of NAACL-HLT}}.
  \bibinfo{pages}{1314--1324}.
\newblock
\href{https://doi.org/10.18653/v1/N18-1119}{doi:\nolinkurl{10.18653/v1/N18-1119}}


\bibitem[Qu et~al\mbox{.}(2025)]%
        {qu2024tokenrec}
\bibfield{author}{\bibinfo{person}{Haohao Qu}, \bibinfo{person}{Wenqi Fan},
  \bibinfo{person}{Zihuai Zhao}, {and} \bibinfo{person}{Qing Li}.}
  \bibinfo{year}{2025}\natexlab{}.
\newblock \showarticletitle{{TokenRec}: Learning to Tokenize {ID} for
  {LLM}-Based Generative Recommendations}.
\newblock \bibinfo{journal}{\emph{IEEE Transactions on Knowledge and Data
  Engineering}} \bibinfo{volume}{37}, \bibinfo{number}{10}
  (\bibinfo{year}{2025}), \bibinfo{pages}{6216--6231}.
\newblock
\href{https://doi.org/10.1109/TKDE.2025.3599265}{doi:\nolinkurl{10.1109/TKDE.2025.3599265}}


\bibitem[Rajput et~al\mbox{.}(2023)]%
        {rajput2023tiger}
\bibfield{author}{\bibinfo{person}{Shashank Rajput}, \bibinfo{person}{Nikhil
  Mehta}, \bibinfo{person}{Anima Singh}, \bibinfo{person}{Raghunandan~H.
  Keshavan}, \bibinfo{person}{Trung Vu}, \bibinfo{person}{Lukasz Heldt},
  \bibinfo{person}{Lichan Hong}, \bibinfo{person}{Yi Tay},
  \bibinfo{person}{Vinh~Q. Tran}, \bibinfo{person}{Jonah Samost},
  \bibinfo{person}{Maciej Kula}, \bibinfo{person}{Ed~H. Chi}, {and}
  \bibinfo{person}{Maheswaran Sathiamoorthy}.} \bibinfo{year}{2023}\natexlab{}.
\newblock \showarticletitle{Recommender Systems with Generative Retrieval}. In
  \bibinfo{booktitle}{\emph{Advances in Neural Information Processing
  Systems}}, Vol.~\bibinfo{volume}{36}.
\newblock


\bibitem[Sahoo et~al\mbox{.}(2024)]%
        {sahoo2024mdlm}
\bibfield{author}{\bibinfo{person}{Subham~Sekhar Sahoo},
  \bibinfo{person}{Marianne Arriola}, \bibinfo{person}{Yair Schiff},
  \bibinfo{person}{Aaron Gokaslan}, \bibinfo{person}{Edgar Marroquin},
  \bibinfo{person}{Justin~T. Chiu}, \bibinfo{person}{Alexander Rush}, {and}
  \bibinfo{person}{Volodymyr Kuleshov}.} \bibinfo{year}{2024}\natexlab{}.
\newblock \showarticletitle{Simple and Effective Masked Diffusion Language
  Models}. In \bibinfo{booktitle}{\emph{Advances in Neural Information
  Processing Systems}}.
\newblock


\bibitem[Shah et~al\mbox{.}(2025)]%
        {shah2025maskgr}
\bibfield{author}{\bibinfo{person}{Kulin Shah}, \bibinfo{person}{Bhuvesh
  Kumar}, \bibinfo{person}{Neil Shah}, {and} \bibinfo{person}{Liam Collins}.}
  \bibinfo{year}{2025}\natexlab{}.
\newblock \showarticletitle{Masked Diffusion for Generative Recommendation}.
\newblock \bibinfo{journal}{\emph{CoRR}}  \bibinfo{volume}{abs/2511.23021}
  (\bibinfo{year}{2025}).
\newblock
\urldef\tempurl%
\url{https://arxiv.org/abs/2511.23021}
\showURL{%
\tempurl}


\bibitem[Stahlberg and Byrne(2019)]%
        {stahlberg2019searcherrors}
\bibfield{author}{\bibinfo{person}{Felix Stahlberg} {and} \bibinfo{person}{Bill
  Byrne}.} \bibinfo{year}{2019}\natexlab{}.
\newblock \showarticletitle{On {NMT} Search Errors and Model Errors: Cat Got
  Your Tongue?}. In \bibinfo{booktitle}{\emph{Proceedings of EMNLP-IJCNLP}}.
  \bibinfo{pages}{3354--3360}.
\newblock
\href{https://doi.org/10.18653/v1/D19-1331}{doi:\nolinkurl{10.18653/v1/D19-1331}}


\bibitem[Stern et~al\mbox{.}(2019)]%
        {stern2019insertion}
\bibfield{author}{\bibinfo{person}{Mitchell Stern}, \bibinfo{person}{William
  Chan}, \bibinfo{person}{Jamie Kiros}, {and} \bibinfo{person}{Jakob
  Uszkoreit}.} \bibinfo{year}{2019}\natexlab{}.
\newblock \showarticletitle{Insertion Transformer: Flexible Sequence Generation
  via Insertion Operations}. In \bibinfo{booktitle}{\emph{Proceedings of the
  36th International Conference on Machine Learning}}
  \emph{(\bibinfo{series}{Proceedings of Machine Learning Research},
  Vol.~\bibinfo{volume}{97})}. \bibinfo{pages}{5976--5985}.
\newblock


\bibitem[Sun et~al\mbox{.}(2019)]%
        {sun2019bert4rec}
\bibfield{author}{\bibinfo{person}{Fei Sun}, \bibinfo{person}{Jun Liu},
  \bibinfo{person}{Jian Wu}, \bibinfo{person}{Changhua Pei},
  \bibinfo{person}{Xiao Lin}, \bibinfo{person}{Wenwu Ou}, {and}
  \bibinfo{person}{Peng Jiang}.} \bibinfo{year}{2019}\natexlab{}.
\newblock \showarticletitle{{BERT4Rec}: Sequential Recommendation with
  Bidirectional Encoder Representations from Transformer}. In
  \bibinfo{booktitle}{\emph{Proceedings of the 28th ACM International
  Conference on Information and Knowledge Management}}.
  \bibinfo{pages}{1441--1450}.
\newblock
\href{https://doi.org/10.1145/3357384.3357895}{doi:\nolinkurl{10.1145/3357384.3357895}}


\bibitem[Sun et~al\mbox{.}(2023)]%
        {sun2023genret}
\bibfield{author}{\bibinfo{person}{Weiwei Sun}, \bibinfo{person}{Lingyong Yan},
  \bibinfo{person}{Zheng Chen}, \bibinfo{person}{Shuaiqiang Wang},
  \bibinfo{person}{Haichao Zhu}, \bibinfo{person}{Pengjie Ren},
  \bibinfo{person}{Zhumin Chen}, \bibinfo{person}{Dawei Yin},
  \bibinfo{person}{Maarten de Rijke}, {and} \bibinfo{person}{Zhaochun Ren}.}
  \bibinfo{year}{2023}\natexlab{}.
\newblock \showarticletitle{Learning to Tokenize for Generative Retrieval}. In
  \bibinfo{booktitle}{\emph{Advances in Neural Information Processing
  Systems}}, Vol.~\bibinfo{volume}{36}. \bibinfo{pages}{7341--7360}.
\newblock


\bibitem[Tay et~al\mbox{.}(2022)]%
        {tay2022dsi}
\bibfield{author}{\bibinfo{person}{Yi Tay}, \bibinfo{person}{Vinh~Q. Tran},
  \bibinfo{person}{Mostafa Dehghani}, \bibinfo{person}{Jianmo Ni},
  \bibinfo{person}{Dara Bahri}, \bibinfo{person}{Harsh Mehta},
  \bibinfo{person}{Zhen Qin}, \bibinfo{person}{Kai Hui}, \bibinfo{person}{Zhe
  Zhao}, \bibinfo{person}{Jai~Prakash Gupta}, \bibinfo{person}{Tal Schuster},
  \bibinfo{person}{William~W. Cohen}, {and} \bibinfo{person}{Donald Metzler}.}
  \bibinfo{year}{2022}\natexlab{}.
\newblock \showarticletitle{Transformer Memory as a Differentiable Search
  Index}. In \bibinfo{booktitle}{\emph{Advances in Neural Information
  Processing Systems}}, Vol.~\bibinfo{volume}{35}.
  \bibinfo{pages}{21831--21843}.
\newblock


\bibitem[Wang et~al\mbox{.}(2024a)]%
        {wang2024letter}
\bibfield{author}{\bibinfo{person}{Wenjie Wang}, \bibinfo{person}{Honghui Bao},
  \bibinfo{person}{Xinyu Lin}, \bibinfo{person}{Jizhi Zhang},
  \bibinfo{person}{Yongqi Li}, \bibinfo{person}{Fuli Feng},
  \bibinfo{person}{See-Kiong Ng}, {and} \bibinfo{person}{Tat-Seng Chua}.}
  \bibinfo{year}{2024}\natexlab{a}.
\newblock \showarticletitle{Learnable Item Tokenization for Generative
  Recommendation}. In \bibinfo{booktitle}{\emph{Proceedings of the 33rd ACM
  International Conference on Information and Knowledge Management}}.
  \bibinfo{publisher}{ACM}, \bibinfo{pages}{2400--2409}.
\newblock
\href{https://doi.org/10.1145/3627673.3679569}{doi:\nolinkurl{10.1145/3627673.3679569}}


\bibitem[Wang et~al\mbox{.}(2022)]%
        {wang2022nci}
\bibfield{author}{\bibinfo{person}{Yujing Wang}, \bibinfo{person}{Yingyan Hou},
  \bibinfo{person}{Haonan Wang}, \bibinfo{person}{Ziming Miao},
  \bibinfo{person}{Shibin Wu}, \bibinfo{person}{Qi Chen},
  \bibinfo{person}{Yuqing Xia}, \bibinfo{person}{Chengmin Chi},
  \bibinfo{person}{Guoshuai Zhao}, \bibinfo{person}{Zheng Liu},
  \bibinfo{person}{Xing Xie}, \bibinfo{person}{Hao Sun},
  \bibinfo{person}{Weiwei Deng}, \bibinfo{person}{Qi Zhang}, {and}
  \bibinfo{person}{Mao Yang}.} \bibinfo{year}{2022}\natexlab{}.
\newblock \showarticletitle{A Neural Corpus Indexer for Document Retrieval}. In
  \bibinfo{booktitle}{\emph{Advances in Neural Information Processing
  Systems}}, Vol.~\bibinfo{volume}{35}. \bibinfo{pages}{25600--25614}.
\newblock


\bibitem[Wang et~al\mbox{.}(2024b)]%
        {wang2024eager}
\bibfield{author}{\bibinfo{person}{Ye Wang}, \bibinfo{person}{Jiahao Xun},
  \bibinfo{person}{Mingjie Hong}, \bibinfo{person}{Jieming Zhu},
  \bibinfo{person}{Tao Jin}, \bibinfo{person}{Wang Lin},
  \bibinfo{person}{Haoyuan Li}, \bibinfo{person}{Linjun Li},
  \bibinfo{person}{Yan Xia}, \bibinfo{person}{Zhou Zhao}, {and}
  \bibinfo{person}{Zhenhua Dong}.} \bibinfo{year}{2024}\natexlab{b}.
\newblock \showarticletitle{{EAGER}: Two-Stream Generative Recommender with
  Behavior-Semantic Collaboration}. In \bibinfo{booktitle}{\emph{Proceedings of
  the 30th ACM SIGKDD Conference on Knowledge Discovery and Data Mining}}.
  \bibinfo{pages}{3245--3254}.
\newblock
\href{https://doi.org/10.1145/3637528.3671885}{doi:\nolinkurl{10.1145/3637528.3671885}}


\bibitem[Wei et~al\mbox{.}(2023)]%
        {wei2023mmssl}
\bibfield{author}{\bibinfo{person}{Wei Wei}, \bibinfo{person}{Chao Huang},
  \bibinfo{person}{Lianghao Xia}, {and} \bibinfo{person}{Chuxu Zhang}.}
  \bibinfo{year}{2023}\natexlab{}.
\newblock \showarticletitle{Multi-Modal Self-Supervised Learning for
  Recommendation}. In \bibinfo{booktitle}{\emph{Proceedings of the ACM Web
  Conference 2023}}. \bibinfo{pages}{790--800}.
\newblock
\href{https://doi.org/10.1145/3543507.3583206}{doi:\nolinkurl{10.1145/3543507.3583206}}


\bibitem[Wei et~al\mbox{.}(2019)]%
        {wei2019mmgcn}
\bibfield{author}{\bibinfo{person}{Yinwei Wei}, \bibinfo{person}{Xiang Wang},
  \bibinfo{person}{Liqiang Nie}, \bibinfo{person}{Xiangnan He},
  \bibinfo{person}{Richang Hong}, {and} \bibinfo{person}{Tat-Seng Chua}.}
  \bibinfo{year}{2019}\natexlab{}.
\newblock \showarticletitle{{MMGCN}: Multi-modal Graph Convolution Network for
  Personalized Recommendation of Micro-video}. In
  \bibinfo{booktitle}{\emph{Proceedings of the 27th ACM International
  Conference on Multimedia}}. \bibinfo{pages}{1437--1445}.
\newblock
\href{https://doi.org/10.1145/3343031.3351034}{doi:\nolinkurl{10.1145/3343031.3351034}}


\bibitem[Wiseman and Rush(2016)]%
        {wiseman2016beam}
\bibfield{author}{\bibinfo{person}{Sam Wiseman} {and}
  \bibinfo{person}{Alexander~M. Rush}.} \bibinfo{year}{2016}\natexlab{}.
\newblock \showarticletitle{Sequence-to-Sequence Learning as Beam-Search
  Optimization}. In \bibinfo{booktitle}{\emph{Proceedings of the 2016
  Conference on Empirical Methods in Natural Language Processing}}.
  \bibinfo{pages}{1296--1306}.
\newblock
\href{https://doi.org/10.18653/v1/D16-1137}{doi:\nolinkurl{10.18653/v1/D16-1137}}


\bibitem[Xia et~al\mbox{.}(2017)]%
        {xia2017deliberation}
\bibfield{author}{\bibinfo{person}{Yingce Xia}, \bibinfo{person}{Fei Tian},
  \bibinfo{person}{Lijun Wu}, \bibinfo{person}{Jianxin Lin},
  \bibinfo{person}{Tao Qin}, \bibinfo{person}{Nenghai Yu}, {and}
  \bibinfo{person}{Tie-Yan Liu}.} \bibinfo{year}{2017}\natexlab{}.
\newblock \showarticletitle{Deliberation Networks: Sequence Generation Beyond
  One-Pass Decoding}. In \bibinfo{booktitle}{\emph{Advances in Neural
  Information Processing Systems}}, Vol.~\bibinfo{volume}{30}.
  \bibinfo{pages}{1784--1794}.
\newblock


\bibitem[Xing et~al\mbox{.}(2026)]%
        {xing2026grc}
\bibfield{author}{\bibinfo{person}{Haibo Xing}, \bibinfo{person}{Hao Deng},
  \bibinfo{person}{Lingyu Mu}, \bibinfo{person}{Jinxin Hu}, \bibinfo{person}{Yu
  Zhang}, \bibinfo{person}{Xiaoyi Zeng}, {and} \bibinfo{person}{Jing Zhang}.}
  \bibinfo{year}{2026}\natexlab{}.
\newblock \showarticletitle{Learning to Reflect and Correct: Towards Better
  Decoding Trajectories for Large-Scale Generative Recommendation}.
\newblock \bibinfo{journal}{\emph{CoRR}}  \bibinfo{volume}{abs/2602.23639}
  (\bibinfo{year}{2026}).
\newblock
\urldef\tempurl%
\url{https://arxiv.org/abs/2602.23639}
\showURL{%
\tempurl}


\bibitem[Yang et~al\mbox{.}(2025)]%
        {yang2024liger}
\bibfield{author}{\bibinfo{person}{Liu Yang}, \bibinfo{person}{Fabian
  Paischer}, \bibinfo{person}{Kaveh Hassani}, \bibinfo{person}{Jiacheng Li},
  \bibinfo{person}{Shuai Shao}, \bibinfo{person}{Zhang~Gabriel Li},
  \bibinfo{person}{Yun He}, \bibinfo{person}{Xue Feng}, \bibinfo{person}{Nima
  Noorshams}, \bibinfo{person}{Sem Park}, \bibinfo{person}{Bo Long},
  \bibinfo{person}{Robert~D. Nowak}, \bibinfo{person}{Xiaoli Gao}, {and}
  \bibinfo{person}{Hamid Eghbalzadeh}.} \bibinfo{year}{2025}\natexlab{}.
\newblock \showarticletitle{Unifying Generative and Dense Retrieval for
  Sequential Recommendation}.
\newblock \bibinfo{journal}{\emph{Transactions on Machine Learning Research}}
  (\bibinfo{year}{2025}).
\newblock


\bibitem[Yang et~al\mbox{.}(2018)]%
        {yang2018beamcurse}
\bibfield{author}{\bibinfo{person}{Yilin Yang}, \bibinfo{person}{Liang Huang},
  {and} \bibinfo{person}{Mingbo Ma}.} \bibinfo{year}{2018}\natexlab{}.
\newblock \showarticletitle{Breaking the Beam Search Curse: A Study of
  (Re-)Scoring Methods and Stopping Criteria for Neural Machine Translation}.
  In \bibinfo{booktitle}{\emph{Proceedings of the 2018 Conference on Empirical
  Methods in Natural Language Processing}}. \bibinfo{pages}{3054--3059}.
\newblock
\href{https://doi.org/10.18653/v1/D18-1342}{doi:\nolinkurl{10.18653/v1/D18-1342}}


\bibitem[Zhai et~al\mbox{.}(2025)]%
        {zhai2025mql4grec}
\bibfield{author}{\bibinfo{person}{Jianyang Zhai}, \bibinfo{person}{Zi-Feng
  Mai}, \bibinfo{person}{Chang-Dong Wang}, \bibinfo{person}{Feidiao Yang},
  \bibinfo{person}{Xiawu Zheng}, \bibinfo{person}{Hui Li}, {and}
  \bibinfo{person}{Yonghong Tian}.} \bibinfo{year}{2025}\natexlab{}.
\newblock \showarticletitle{Multimodal Quantitative Language for Generative
  Recommendation}. In \bibinfo{booktitle}{\emph{International Conference on
  Learning Representations}}.
\newblock


\bibitem[Zhang et~al\mbox{.}(2026b)]%
        {zhang2026macrec}
\bibfield{author}{\bibinfo{person}{Fuwei Zhang}, \bibinfo{person}{Xiaoyu Liu},
  \bibinfo{person}{Dongbo Xi}, \bibinfo{person}{Jishen Yin},
  \bibinfo{person}{Huan Chen}, \bibinfo{person}{Peng Yan},
  \bibinfo{person}{Fuzhen Zhuang}, {and} \bibinfo{person}{Zhao Zhang}.}
  \bibinfo{year}{2026}\natexlab{b}.
\newblock \showarticletitle{Multi-Aspect Cross-modal Quantization for
  Generative Recommendation}. In \bibinfo{booktitle}{\emph{Proceedings of the
  Fortieth AAAI Conference on Artificial Intelligence}},
  Vol.~\bibinfo{volume}{40}. \bibinfo{pages}{16271--16279}.
\newblock
\href{https://doi.org/10.1609/aaai.v40i19.38664}{doi:\nolinkurl{10.1609/aaai.v40i19.38664}}


\bibitem[Zhang et~al\mbox{.}(2026a)]%
        {zhang2026hcgrec}
\bibfield{author}{\bibinfo{person}{Kangning Zhang}, \bibinfo{person}{Haotian
  Fang}, \bibinfo{person}{Xukun Luo}, \bibinfo{person}{Hao Yin},
  \bibinfo{person}{Yang Gao}, \bibinfo{person}{Peng Yan},
  \bibinfo{person}{Weiwen Liu}, \bibinfo{person}{Weinan Zhang}, {and}
  \bibinfo{person}{Yong Yu}.} \bibinfo{year}{2026}\natexlab{a}.
\newblock \showarticletitle{Learning from Unreachable Rewards: Hint-Conditioned
  Reinforcement Learning for Generative Recommendation}. In
  \bibinfo{booktitle}{\emph{Proceedings of the 35th ACM International
  Conference on Information and Knowledge Management}}.
\newblock
\href{https://doi.org/10.1145/3799682.3840842}{doi:\nolinkurl{10.1145/3799682.3840842}}


\bibitem[Zheng et~al\mbox{.}(2024)]%
        {zheng2023lcrec}
\bibfield{author}{\bibinfo{person}{Bowen Zheng}, \bibinfo{person}{Yupeng Hou},
  \bibinfo{person}{Hongyu Lu}, \bibinfo{person}{Yu Chen},
  \bibinfo{person}{Wayne~Xin Zhao}, \bibinfo{person}{Ming Chen}, {and}
  \bibinfo{person}{Ji-Rong Wen}.} \bibinfo{year}{2024}\natexlab{}.
\newblock \showarticletitle{Adapting Large Language Models by Integrating
  Collaborative Semantics for Recommendation}. In
  \bibinfo{booktitle}{\emph{2024 IEEE 40th International Conference on Data
  Engineering}}. \bibinfo{publisher}{IEEE}, \bibinfo{pages}{1435--1448}.
\newblock
\href{https://doi.org/10.1109/ICDE60146.2024.00118}{doi:\nolinkurl{10.1109/ICDE60146.2024.00118}}


\bibitem[Zhou and Shen(2023)]%
        {zhou2023freedom}
\bibfield{author}{\bibinfo{person}{Xin Zhou} {and} \bibinfo{person}{Zhiqi
  Shen}.} \bibinfo{year}{2023}\natexlab{}.
\newblock \showarticletitle{A Tale of Two Graphs: Freezing and Denoising Graph
  Structures for Multimodal Recommendation}. In
  \bibinfo{booktitle}{\emph{Proceedings of the 31st ACM International
  Conference on Multimedia}}. \bibinfo{pages}{935--943}.
\newblock
\href{https://doi.org/10.1145/3581783.3611948}{doi:\nolinkurl{10.1145/3581783.3611948}}


\bibitem[Zhu et~al\mbox{.}(2019)]%
        {zhu2019jtm}
\bibfield{author}{\bibinfo{person}{Han Zhu}, \bibinfo{person}{Daqing Chang},
  \bibinfo{person}{Ziru Xu}, \bibinfo{person}{Pengye Zhang},
  \bibinfo{person}{Xiang Li}, \bibinfo{person}{Jie He}, \bibinfo{person}{Han
  Li}, \bibinfo{person}{Jian Xu}, {and} \bibinfo{person}{Kun Gai}.}
  \bibinfo{year}{2019}\natexlab{}.
\newblock \showarticletitle{Joint Optimization of Tree-based Index and Deep
  Model for Recommender Systems}. In \bibinfo{booktitle}{\emph{Advances in
  Neural Information Processing Systems}}, Vol.~\bibinfo{volume}{32}.
  \bibinfo{pages}{3973--3982}.
\newblock


\bibitem[Zhu et~al\mbox{.}(2018)]%
        {zhu2018tdm}
\bibfield{author}{\bibinfo{person}{Han Zhu}, \bibinfo{person}{Xiang Li},
  \bibinfo{person}{Pengye Zhang}, \bibinfo{person}{Guozheng Li},
  \bibinfo{person}{Jie He}, \bibinfo{person}{Han Li}, {and}
  \bibinfo{person}{Kun Gai}.} \bibinfo{year}{2018}\natexlab{}.
\newblock \showarticletitle{Learning Tree-based Deep Model for Recommender
  Systems}. In \bibinfo{booktitle}{\emph{Proceedings of the 24th ACM SIGKDD
  International Conference on Knowledge Discovery and Data Mining}}.
  \bibinfo{pages}{1079--1088}.
\newblock
\href{https://doi.org/10.1145/3219819.3219826}{doi:\nolinkurl{10.1145/3219819.3219826}}


\end{thebibliography}
